\documentclass[review,aog]{igs}

\usepackage[utf8]{inputenc}

\usepackage{mathabx}
\usepackage{siunitx}

\usepackage[english]{babel}

\usepackage{array}
\usepackage{booktabs} 
\usepackage{xcolor} 
\usepackage{subcaption}
\usepackage{float}
\usepackage{multirow}
\usepackage{longtable}
\usepackage{needspace}
\usepackage{amsmath}
\usepackage{amssymb}
\usepackage{graphicx}
\usepackage{textcomp}
\usepackage[hidelinks]{hyperref}

\newcommand{\btheta}{\boldsymbol{\theta}}
\newcommand{\bpsi}{\boldsymbol{\psi}}

\newcommand{\by}{\mathbf{y}}

\title{Bayesian learning and data assimilation with differentiable glacier mass-balance models}
\author{Pragay Shourya Moudgil$^1$, Kristoffer Aalstad$^1$, Regine Hock$^{1,2}$}

\affiliation{%
    $^1$Department of Geosciences, University of Oslo, Oslo, Norway\\
    $^2$Geophysical Institute, University of Alaska Fairbanks, Fairbanks, Alaska, USA\\
  Correspondence: Pragay Shourya Moudgil 
  \email{pragaysm@uio.no}}
  
\begin{document}
\nolinenumbers

\maketitle

\begin{abstract}
Reanalyses and projections of glacier mass change require accurate predictions and uncertainty estimates; yet, such inference typically relies on expensive Monte Carlo methods. We propose the Laplace-based particle batch smoother (LaPBS), a hybrid gradient-guided ensemble-based method for parameter inference and hyperparameter learning in a differentiable temperature-index model. In a synthetic twin experiment, LaPBS closely matched a benchmark $10^6$-particle approximation of the posterior by using only $300$ particles, whereas the parameter medians of a standard particle batch smoother remained unstable with up to $20{,}000$ particles. The LaPBS parameter medians were stable from as few as $100$ particles. We then extended the LaPBS to hierarchical inference, with annual parameters drawn from a climatological distribution, and tested it with synthetic data, where hierarchical inference improved validation coverage of the $95\%$ predictive interval from $72\%$ (static) to $84\%$ for winter and from $76\%$ to $92\%$ for annual mass balance. For glacier-wide observations of four glaciers in Switzerland and Scandinavia, static inference covered $94\%$ (winter) and $96\%$ (annual) of balances during calibration but only $81\%$ and $80\%$ during validation, whereas hierarchical inference improved validation coverage to $89\%$ and $98\%$. Overall, LaPBS efficiently calibrates the model, quantifies uncertainty, and enables rapid hierarchical inference via hyperparameter learning.
\end{abstract}

\section{Introduction}
Glaciers are among the most visible indicators of climate change. Between 2000 and 2023, glaciers lost $273 \pm 16$ gigatonnes of ice annually, with the rate of mass loss increasing by $36 \pm 10$\% between the first (2000--11) and second (2012--23) halves of the period, according to recent observation-based reconstructions \citep{glambie2025community}. By 2100, glaciers are projected to lose between $26 \pm 6$\% under a $1.5\,^{\circ}\mathrm{C}$ warming scenario and $41 \pm 11$\% under a $4\,^{\circ}\mathrm{C}$ scenario, relative to their 2015 mass \citep{rounce2023global}. This loss corresponds to a sea-level equivalent of $90 \pm 26$ to $154 \pm 44$ mm and could lead to the disappearance of $49 \pm 9$\% to $83 \pm 7$\% of glaciers \citep{rounce2023global}. As glaciers are expected to remain important contributors to sea-level rise in the 21st century in response to anticipated global warming \citep{hock2019glaciermip}, reliable reanalysis, nowcasting, and projections of glacier mass change are required. To produce such estimates, we need well-calibrated models that can simulate glacier evolution at regional to global scales. However, these estimates also come with uncertainty that should be quantified properly, as the associated ranges are large and differ among studies \citep{zekollari2024twenty}.

At the core of glacier models is a surface mass-balance model, which is most commonly based on a temperature-index approach \citep{radic2011regionally, huss2015new, hock2019glaciermip, zekollari2024twenty, zekollari2025glaciermip}. Temperature-index models calculate melt as a function of air temperature using a degree-day factor \citep{hock2003temperature}, whereas accumulation is typically estimated from precipitation when air temperature falls below a prescribed threshold. Their computational efficiency and limited data requirements make them particularly suitable for large-scale applications. Despite their simplicity, they can often perform comparably to or better than energy-balance models on the catchment scale \citep{hock1997areal}. Nevertheless, their application to individual glaciers requires calibration. This typically involves adjusting parameters such as the temperature bias, the precipitation factor, and the degree-day factor, which are major sources of model uncertainty \citep{marzeion2020partition, schuster2023glacier}. 

Various strategies have been used to calibrate mass-balance models, but model parameters remain poorly constrained due to the sparse and uneven distribution of in situ observations \citep{huss2015new}, especially in large-scale glacier mass-balance modelling. Early regional-scale studies calibrated models against seasonal or annual mass-balance observations from a limited number of glaciers, and then transferred parameter values to unobserved glaciers using climate-based regressions, regional interpolation, mean calibrated values, or cross-validation \citep{radic2011regionally,radic2014regional,marzeion2012past}. \citet{huss2015new} extended the calibration to poorly observed regions by adjusting model parameters to reproduce regional geodetic mass-balance estimates. More recent approaches calibrated models using glacier-specific geodetic mass-balance estimates, which are available for nearly all glaciers globally \citep{schuster2023glacier,zekollari2024twenty,hugonnet2021accelerated}. However, these estimates typically provide only a single glacier-wide constraint. As multiple parameter combinations can reproduce the same observed mass balance \citep[equifinality;][]{rounce2020quantify,schuster2023glacier}, a single parameter set hides the parameter uncertainty. 

Recently, Bayesian methods have been used to jointly calibrate glacier mass-balance model parameters while quantifying uncertainty arising from observational error and equifinality. For example, \citet{rounce2020quantify} used Markov chain Monte Carlo \citep[MCMC;][]{Craiu2026} to calibrate the precipitation factor, temperature bias, and degree-day factor for individual glaciers in High Mountain Asia using geodetic mass-balance observations. Using an emulator, \citet{rounce2023global} subsequently extended this framework to global calibration with glacier-specific geodetic mass-balance estimates from \citet{hugonnet2021accelerated}. MCMC-based studies have also shown that combining seasonal glaciological observations with geodetic estimates can better constrain accumulation and ablation processes \citep{sjursen2023calibration,sjursen2025application}. However, these studies infer a static (i.e., time-invariant) set of parameters, which assumes one fixed parameter distribution for all years. 

Beyond MCMC-based calibration, more efficient ensemble-based data-assimilation methods \citep{Evensen2022} have recently been applied to glacier mass-balance models. Particle filters and smoothers have been used to assimilate near-real-time point mass-balance, snow-depth, and albedo observations into temperature-index and energy-balance models \citep{landmann2021neartime,cao2025,cao2026quantity}. Recent developments include adaptive particle batch smoothers for cryospheric applications \citep{aalstad2026gmd}, joint calibration of surface mass balance and frontal-ablation processes \citep{yang2026joint}, and spatial or temporal hierarchical approaches that share information among glaciers or balance years \citep{guillet2026borrowing,aalstad2026hier}. However, even these ensemble-based methods can become computationally expensive due to the number of model runs involved as model complexity and/or the dimensionality of the parameter space increases. 

An alternative approach is to use gradient-based methods, facilitated by automatic-differentiation frameworks \citep{Sapienza2025} that have been widely applied in deep learning \citep{Murphy2023}. Frameworks such as PyTorch \citep{paszke2019pytorch} are not limited to neural networks and can also be applied to physically based models, making them differentiable. In glaciology, this has already enabled hybrid glacier models that embed neural networks in differentiable physical models \citep{jordi2023odinn,maslov2026glaunti}. These gradient-based methods also offer a rapid Bayesian approach to learning hyperparameters via the Laplace approximation, as pioneered for shallow neural networks by \citet{MacKay1992} and recently revived by \citet{daxberger2021} for deep learning.

Gradient-based uncertainty quantification using a Laplace approximation combined with an ice-flow model and a statistical surface mass-balance field has also recently been implemented by \citet{brinkerhoff2025demise}. However, to our knowledge, this approach has not been applied to the parameters of temperature-index mass-balance models or hybridised with ensemble-based data assimilation. Since gradient-based optimisation and the Laplace approximation scale better with the number of parameters than sampling \citep{snyder2008obstacles,baydin2018automatic,daxberger2021}, this facilitates extensions from static parameters to annually varying parameters drawn from a shared climatological distribution via hierarchical inference \citep{aalstad2026hier}.

Therefore, in this study, we develop a differentiable temperature-index model and utilise the resulting gradients to construct a Laplace approximation of the parameter posterior. Because this approximation assumes a Gaussian posterior, we also test the Laplace-based particle batch smoother (LaPBS), a hybrid method for gradient-guided importance sampling. The approach is first evaluated in twin experiments on Storglaci\"aren, using synthetic glacier-wide winter and annual mass balances. These experiments compare the Laplace approximation, the standard unguided particle batch smoother, and LaPBS, and then extend the framework to hierarchical parameter inference. Finally, we compare static and hierarchical parameter inference using observed mass balances on four glaciers in Scandinavia and the Swiss Alps, chosen because of long seasonal balance observations, as a proof of concept before regional or global application. We address two central questions: first, whether using a Laplace approximation as a proposal distribution can yield posterior estimates and predictions more efficiently than the standard particle batch smoother, and second, whether this approach can be extended to hierarchical parameter inference to improve upon static inference. 

\section{Study areas}
\label{subsec: study area}

\begin{figure}
    \centering
    \includegraphics[width=\linewidth]{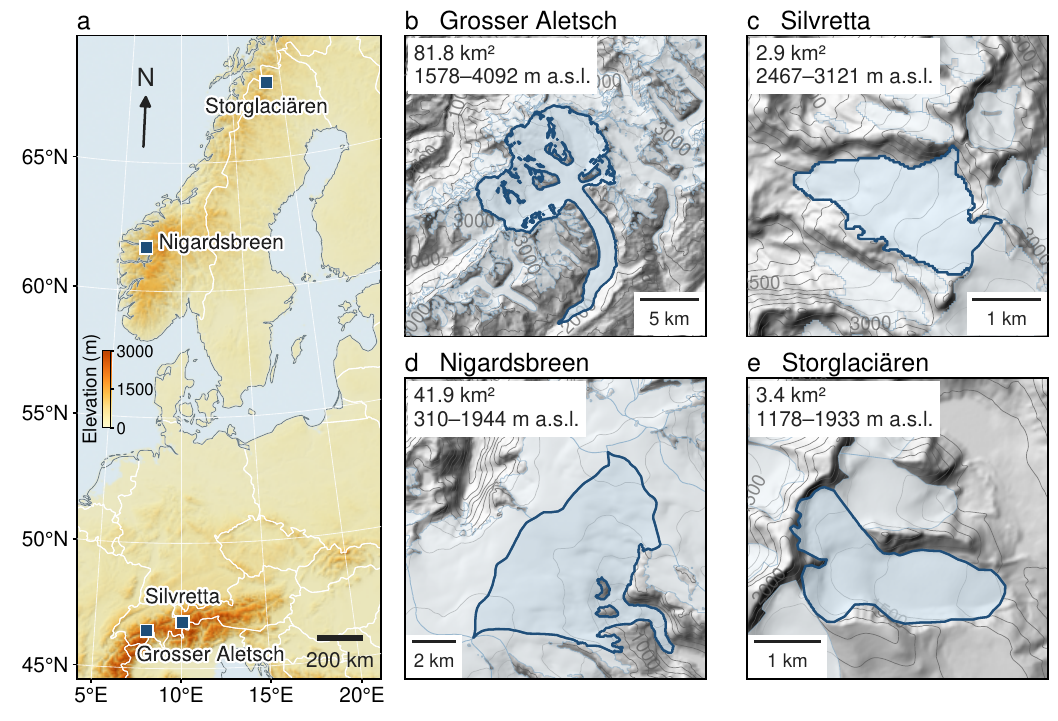}
    \caption{Overview of the four study glaciers Grosser Aletsch, Silvretta, Nigardsbreen, and Storglaci\"aren. (a) Glacier locations shown on the ETOPO 2022 global relief model \citep{etopo2022}. (b--e) Glacier outlines, elevation ranges, and areas from the Randolph Glacier Inventory \citep{rgi2023}, displayed on hillshade and elevation contours derived from the Copernicus GLO-30 digital elevation model \citep{copernicusdem}.}
    \label{fig:study area}
\end{figure}

To evaluate the robustness and scalability of the proposed data-assimilation method, four glaciers with long in situ mass-balance records were selected from two regions. Grosser Aletsch and Silvretta are located in the Swiss Alps, while Storglaci\"aren and Nigardsbreen are located in Sweden and Norway, respectively. The four glaciers span a wide range of sizes and elevation distributions within the Swiss Alps and Scandinavia (Fig.~\ref{fig:study area}; Table~\ref{tab:glaciers}). Silvretta, Grosser Aletsch, and Nigardsbreen are considered temperate, whereas Storglaci\"aren is about $85\%$ temperate and contains a cold surface layer in parts of the ablation area.

\begin{table*}
\centering
\caption{Overview of the study glaciers. $z_\mathrm{c}$ denotes the reference elevation of the meteorological forcing, while $z_\mathrm{min}$, $z_\mathrm{med}$, and $z_\mathrm{max}$ denote the minimum, median, and maximum glacier elevations, respectively. The period refers to the balance years with available observations, which are not necessarily continuous.}
\label{tab:glaciers}
\small
\begin{tabular}{lrrrrrcl}
\toprule
Glacier & Area & $z_\mathrm{c}$ & $z_\mathrm{min}$ & $z_\mathrm{med}$ & $z_\mathrm{max}$  & Period & Source \\
 & ($\textrm{km}^2$)& (m) & (m) & (m) & (m) & (years) & \\
\midrule
\csname @@input\endcsname tables/glaciers.tex 
\bottomrule
\end{tabular}

\vspace{2pt}
\begin{minipage}{\textwidth}
\footnotesize
\textsuperscript{a}\,World Glacier Monitoring Service (WGMS) \citep{WGMS2026fog}.\\
\textsuperscript{b}\,Glacier Monitoring Switzerland (GLAMOS) \citep{GLAMOS2025}.
\end{minipage}
\end{table*}

\section{Data}

\subsection{Mass balance}

We calibrate the mass-balance model using glacier-wide winter and annual mass-balance observations derived from in situ stake measurements and/or geodetic methods. The observation records, provided by WGMS and GLAMOS (Table~\ref{tab:glaciers}), cover most of the ERA5 reanalysis period \citep{hersbach2020era5}. For simplicity, we assume observation-error standard deviations of $\sigma_\mathrm{W} = 0.3\ \mathrm{m\ w.e.}$ and $\sigma_\mathrm{A} = 0.4\ \mathrm{m\ w.e.}$ for winter and annual mass balance, respectively, following \citet{zemp2013reanalysing}. In addition, we generated synthetic mass-balance observations for Storglaci\"aren for the twin experiments, as described in Section~`\nameref{subsubsec: compare three methods}'.

\subsection{Forcing data}
We force the model with the ERA5 atmospheric reanalysis product \citep{hersbach2020era5}. ERA5 is the fifth-generation global reanalysis developed by the European Centre for Medium-Range Weather Forecasts (ECMWF) and is available from 1940 to the present at its native hourly temporal resolution and $0.25^{\circ}$ spatial resolution. Although ERA5 provides a wide range of atmospheric, land, and oceanic variables, we only use 2~m air temperature and total precipitation from the surface level. Despite its relatively coarse spatial resolution, ERA5 currently represents the state of the art in global atmospheric reanalysis in terms of resolution and skill, and is widely used in global glacier modelling studies \citep{rounce2020quantify, rounce2023global}. Atmospheric forcing for each glacier is obtained by applying nearest-neighbour interpolation, selecting the ERA5 grid point closest to the glacier centroid.

\section{Experimental design}

\subsection{Mass-balance model}
\label{sec: surface mass balance model}
We simulate the surface mass balance at a daily resolution on elevation bands using gridded near-surface air temperature and precipitation data. The model physics follows parametrisations for surface accumulation and ablation used in several global glacier-evolution models (e.g., OGGM, \citealp{oggmgeopaper}; PyGEM, \citealp{rounce2023global}; GloGEM, \citealp{huss2015new}). For simplicity, we will henceforth refer to this model as a temperature-index model, although, strictly speaking, this only refers to the ablation component \citep{hock2003temperature}.

The surface mass balance rate on the $(k+1)$-th day within a given balance year can be written as:

\begin{equation}
    \dot{b}_{k+1}
    =
    \dot{c}_{k+1}
    -
    \dot{a}_{k+1}
    ,
\label{eq: surface mass balance eq}  
\end{equation}

where $\dot{a}_{k+1}$ is the ablation rate and $\dot{c}_{k+1}$ is the accumulation rate. The ablation rate $\dot{a}_{k+1}$ is determined using a temperature-index model \citep{hock2003temperature} as:

\begin{equation}
   \dot{a}_{k+1}
    =
    f \,\max\bigl(T_{k+1}-T_\mathrm{s},\ 0\bigr), 
\end{equation}

where $f$ $[{\rm mm \ w.e. \ K^{-1} \ d^{-1}}]$ is the degree-day factor, $T_\mathrm{s} = 273.15\ {\rm K}$ is the freezing point of water, and $T_{k+1}$ is the bias-corrected, topographically downscaled daily 2~m temperature. The surface accumulation rate $\dot{c}_{k+1}$ in Eq.~\eqref{eq: surface mass balance eq} is calculated as:

\begin{equation}
    \dot{c}_{k+1}
    =
    s_{k+1} P_{k+1},
\end{equation}

where $P_{k+1}$ denotes the bias-corrected and topographically downscaled daily total precipitation. To partition total precipitation into solid and liquid phases, we compute the snowfall fraction $0\leq s_{k+1} \leq 1$. For this, we apply a linear transition scheme following \citet{jennings2018spatial}, in which precipitation falling at temperatures below $T_\mathrm{s}$ is snow ($s_{k+1}=1$), precipitation at temperatures above $T_\mathrm{s} + 2\ {\rm K}$ is rain ($s_{k+1}=0$), and a mixture falls in between.

Precipitation $P_{k+1} = P(z,k+1)$ and air temperature $T_{k+1} = T(z,k+1)$ at elevation $z$ and day $k+1$ are estimated using horizontal nearest-neighbour interpolation by selecting the closest ERA5 forcing grid cell at elevation $z_\mathrm{c}$ to the glacier centroid and are further adjusted for each elevation band. Precipitation is obtained as:

\begin{equation}
    P_{k+1}
    =
    \bar{P}_{k+1} \, k_\mathrm{p} \bigl(1 + \gamma_\mathrm{p} (z - z_\mathrm{c})\bigr) \, ,
\end{equation}

where $\bar{P}_{k+1}$ is ERA5 total precipitation derived from nearest-neighbour interpolation, $k_\mathrm{p}$ is a precipitation factor used to bias-correct and adjust precipitation to the glacier surface, and $\gamma_\mathrm{p}$ is a time-invariant precipitation gradient, assumed to be $10^{-4}\ {\rm m^{-1}}$ following \citet{huss2015new}. Similarly, air temperature $T_{k+1}$ is obtained as:

\begin{equation}
    T_{k+1}
    =
    \bar{T}_{k+1}
    -
    \gamma_\mathrm{T} (z - z_\mathrm{c})
    +
    T_{\mathrm{bias}},
\end{equation}

where $\bar{T}_{k+1}$ [K] denotes the daily mean ERA5 near-surface air temperature derived from nearest-neighbour interpolation, $\gamma_\mathrm{T}$ is a uniform temperature lapse rate of $0.0065\ \mathrm{K\,m^{-1}}$ following \citet{oggmgeopaper}, applied between the forcing-grid elevation and the glacier elevation, and $T_{\mathrm{bias}}$ [K] denotes a bias parameter.

Glacier-wide specific mass balance is computed as the mean surface mass balance across area-weighted elevation bands derived from the 50~m glacier hypsometry of the Randolph Glacier Inventory \citep{rgi2023}. To calibrate this model, we infer three uncertain parameters, namely, the degree-day factor $f$ [mm\ w.e.\ K$^{-1}$\ d$^{-1}$], the precipitation factor $k_\mathrm{p}$, and the temperature bias $T_{\mathrm{bias}}$. While recent studies \citep[e.g.,][]{rounce2020quantify, sjursen2025application} track surface changes from snow to firn to ice, we calibrate a single spatially uniform degree-day factor \citep{marzeion2012past,oggmgeopaper}, for computational efficiency without loss of generality.

\subsection{Parameter estimation and uncertainty quantification}

\begin{figure}
    \centering
    \includegraphics[width=\linewidth]{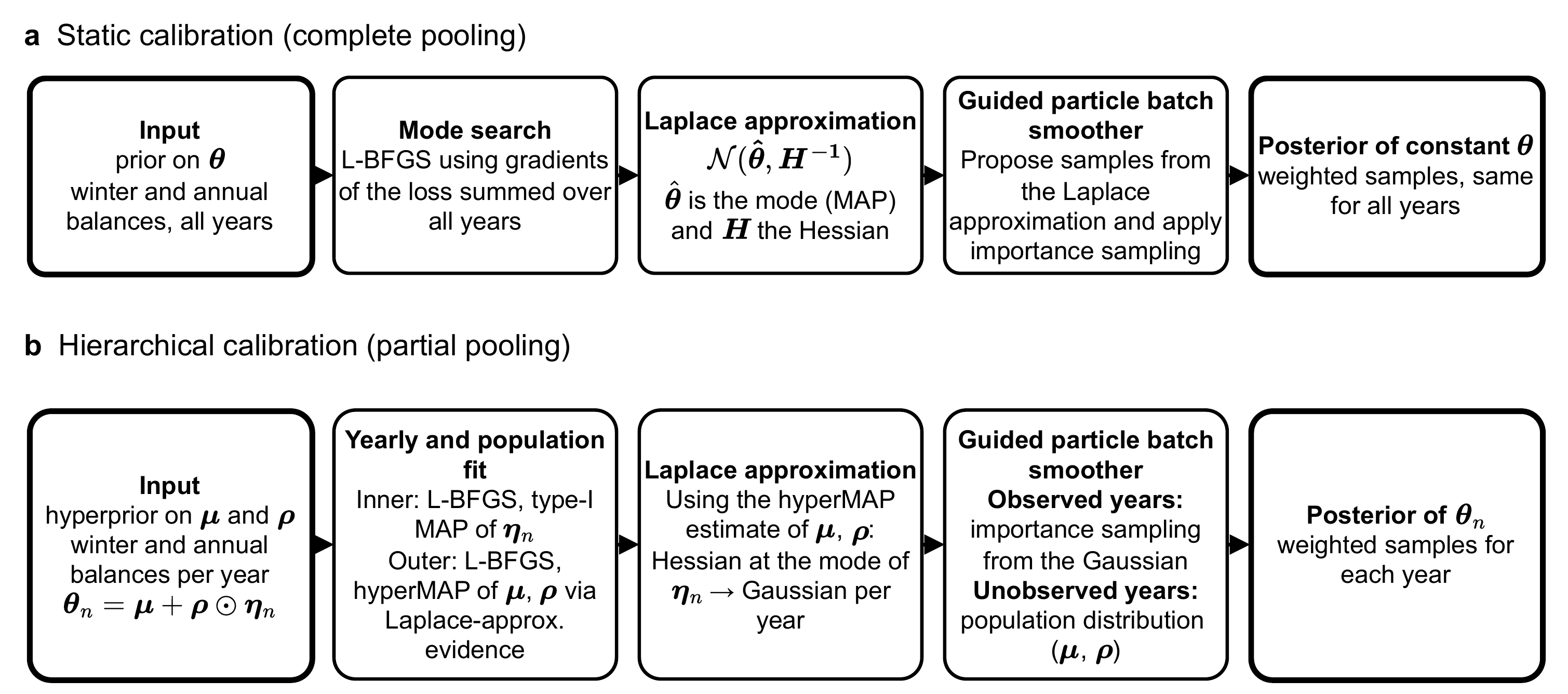}
    \caption{Flowchart of the workflow for static and hierarchical parameter inference. (a) A time-invariant parameter vector $\btheta$ (log degree-day factor $f$, log precipitation factor $k_\mathrm{p}$, temperature bias $T_\mathrm{bias}$) is inferred using independent Gaussian priors for each component. A Laplace approximation centred on the maximum a posteriori (MAP) estimate is then used as the proposal distribution for the particle batch smoother, giving the Laplace-based particle batch smoother (LaPBS). (b) Year-specific parameters are defined as $\btheta_n = \boldsymbol{\mu} + \boldsymbol{\rho} \odot \boldsymbol{\eta}_n$, where $\boldsymbol{\eta}_n$ are standard normal latent variables. Hyperpriors are placed on $\boldsymbol{\mu}$ and $\boldsymbol{\rho}_\mathrm{u}$ (with $\boldsymbol{\rho}=\mathrm{softplus}(\boldsymbol{\rho}_\mathrm{u})$), which are then estimated by maximising their Laplace-approximated marginal posterior (hyperMAP). For each year, a Laplace approximation centred on the MAP estimate of $\boldsymbol{\eta}_n$ provides the proposal distribution for the particle batch smoother. Without observations, the proposal equals the prior, and the posterior is the fitted climatological distribution $\mathcal{N}\!\left(\hat{\boldsymbol{\mu}}, \operatorname{diag}(\hat{\boldsymbol{\rho}}^2)\right)$.}
    \label{fig:algorithm}
\end{figure}

\begin{table*}
\centering
\caption{Calibrated (transformed) parameters and their normal priors. In static inference, the prior is placed on the parameters $\btheta$; in hierarchical inference, it is placed on the climatological mean $\boldsymbol{\mu}$ and (unconstrained) spread $\boldsymbol{\rho}_\mathrm{u}$. Prior means and standard deviations (SD) are given in the fitted space.}
\label{tab:parameters}
\small
\begin{tabular*}{\textwidth}{@{\extracolsep{\fill}}lllrr}
\toprule
Parameter & Unit & Fitted as & Prior mean & Prior SD \\
\midrule
\multicolumn{5}{l}{\textit{Parameters (static) or climatological mean (hierarchical)}} \\
Degree-day factor, $f$ & mm w.e.\,K$^{-1}$\,d$^{-1}$ & $\log( f)$ & $\log(5.5)$ & 0.4 \\
Precipitation factor, $k_\mathrm{p}$ & -- & $\log(k_\mathrm{p})$ & $\log(1)$ & 0.4 \\
Temperature bias, $T_\mathrm{bias}$ & K & $T_\mathrm{bias}$ & 0 & 5.0 \\
\addlinespace
\multicolumn{5}{l}{\textit{Year-to-year spread (hierarchical)}\textsuperscript{a}} \\
Spread of $\log(f)$, $\rho_1$ & -- & $\rho_{\mathrm{u},1}$ & $-1.51$ & 0.2 \\
Spread of $\log(k_\mathrm{p})$, $\rho_2$ & -- & $\rho_{\mathrm{u},2}$ & $-1.51$ & 0.2 \\
Spread of $T_\mathrm{bias}$, $\rho_3$ & K & $\rho_{\mathrm{u},3}$ & $-0.71$ & 0.3 \\
\addlinespace
\multicolumn{5}{l}{\textit{Annual anomaly (hierarchical)}\textsuperscript{b}} \\
Standardised anomaly, $\boldsymbol{\eta}_n$ & -- & $\boldsymbol{\eta}_n$ & 0 & 1 \\
\bottomrule
\end{tabular*}

\vspace{2pt}
\begin{minipage}{\textwidth}
\footnotesize
\textsuperscript{a}\,$\rho = \log(1 + e^{\rho_\mathrm{u}})$; the prior means correspond to $\boldsymbol{\rho} = (0.2, 0.2, 0.4)$.\\
\textsuperscript{b}\,Three per balance year indexed by $n$, i.e., $\btheta_n = \boldsymbol{\mu} + \boldsymbol{\rho} \odot \boldsymbol{\eta}_n$.
\end{minipage}
\end{table*}

\subsubsection{Static parameter inference (complete pooling)}
We calibrate the parameter vector $\btheta = [\log(f),\ \log(k_\mathrm{p}), \ T_{\mathrm{bias}}]$ within a Bayesian data-assimilation framework (Fig.~\ref{fig:algorithm}). To enforce physical constraints during inference while facilitating optimisation and sampling, the degree-day factor ($f$) and precipitation factor ($k_\mathrm{p}$) were logarithmically transformed from a constrained strictly positive physical space to an unconstrained space via the $\log(\cdot)$ transform following \citet{AlonsoGonzalez2022}. During each forward execution of the temperature-index model, these parameters were transformed back to physical space via the $\exp(\cdot)$ transform to compute glacier mass balance. 

Given a vector of observed annual and winter glacier-wide mass balances $\by$, we can infer the posterior distribution over the model parameters $p(\btheta\mid \by )$ using Bayes' rule as:

\begin{equation}
    p(\btheta\mid \by) \ = \ \frac{p(\by \mid \btheta)p(\btheta)}{p(\by)} \, , \label{eq:Bayes}
\end{equation}

where $p(\btheta)$ is the prior probability density encoding available information about the parameters before considering the data, $p(\by \mid \btheta)$ is the likelihood which measures how well the data $\by$ fit our model with parameters $\btheta$, and $p(\by)$ is called the evidence or marginal likelihood that serves as a normalising constant and is also used at higher levels of inference \citep{mackay2003information}. In this non-hierarchical formulation, the fixed hyperparameters controlling the static parameter prior (see Table~\ref{tab:parameters}) are kept implicit for economy and are assumed to be known.

Our temperature-index model is implemented in PyTorch \citep{paszke2019pytorch}, resulting in a fully differentiable pipeline. To determine the maximum a posteriori (MAP) estimate, we aim to minimise the loss function ($\mathcal{L}(\btheta)$), which combines a sum-of-squared-errors term associated with the likelihood and a parameter prior regularisation term, corresponding to the negative log of the posterior in Eq.~\eqref{eq:Bayes} up to an additive constant \citep{Murphy2023}. This loss function ($\mathcal{L}(\btheta)$) is written as:

\begin{equation}
    \mathcal{L}(\btheta)\ = \ \sum_{i=1}^{N_\mathrm{o}}\frac{(y_i-\mathcal{G}_i(\btheta))^2}{2\sigma_{y_i}^2}\ 
    + \ 
    \sum_{j=1}^{3}\frac{(\theta_j-\mu_{j})^2}{2\sigma_j^2}
\end{equation}

where $y_i$ is the observed winter or annual mass balance contained in the $N_\mathrm{o} \times 1$ observation vector $\by$, $\mathcal{G}_i(\btheta)$ is the corresponding predicted observation from the forward model with parameters $\btheta$, $\sigma_{y_i}$ is the observation-error standard deviation associated with $y_i$, and $\mu_j$ and $\sigma_j$ are the prior mean and standard deviation, respectively, for (unconstrained) parameter $\theta_j$ in the uncertain parameter vector $\btheta$.

Since the entire architecture is built in PyTorch, allowing for automatic differentiation, we employed the gradient-based Limited-memory Broyden--Fletcher--Goldfarb--Shanno \citep[L-BFGS;][]{nocedal1980updating} optimisation algorithm. The L-BFGS algorithm was configured with a learning rate of 1.0, a history size of 100 updates, a strong-Wolfe line search, and at most 100 iterations to find the optimal MAP vector $\widehat{\btheta}$:

\begin{equation}
    \widehat{\btheta} \ = \ \arg\!\min_{\btheta} \mathcal{L}(\btheta) 
\end{equation}

We use the Laplace approximation \citep{MacKay1992,MacKay1998,mackay2003information}, which was used as the proposal distribution for the LaPBS (Section~`\nameref{subsubsec: lapbs}') and evaluated as a standalone method in Experiment~1a (Section~`\nameref{subsubsec: compare three methods}'). It approximates the posterior by a Gaussian centred on the MAP estimate, $p(\btheta \mid \by) \approx \mathcal{N}(\btheta \mid \widehat{\btheta}, \boldsymbol{\Sigma})$, with covariance $\boldsymbol{\Sigma}=\mathbf{H}^{-1}$, where $\mathbf{H}$ is the Hessian of the total loss evaluated at the MAP estimate:

\begin{equation}
    \mathbf{H} = \nabla_{\btheta}^2\mathcal{L}(\btheta)\big|_{\boldsymbol{\theta}=\widehat{\btheta}}=\left[\frac{\partial^2 \mathcal{L}}{\partial \theta_i \partial \theta_j}\right]_{\boldsymbol{\theta}=\widehat{\btheta}}\, .
\end{equation}

This $3\times 3$ Hessian matrix was determined using PyTorch's \texttt{autograd}, and we used the Cholesky decomposition to solve for the inverse \citep[see][]{Rasmussen2005} and obtain the covariance matrix $\boldsymbol{\Sigma}$.

\subsubsection{Hierarchical parameter inference (partial pooling)}
\label{subsubsec: hierarichal}
In our hierarchical Bayesian inference approach, we aim to infer the joint posterior over the annual parameters contained in the parameter vector $\btheta= \{\btheta_n\}_{n=1}^{N_\mathrm{y}}$ and climatological prior hyperparameters $\bpsi$ following \citet{aalstad2026hier}. The annual parameters $\btheta_n=\left[\log(f_n),\,\log(k_{\mathrm{p},n}),\,T_{\mathrm{bias},n}\right]$ represent annual summaries of meteorological forcing errors and unresolved processes in our forward model across $N_\mathrm{y}$ distinct balance years. The global hyperparameters $\bpsi=[\boldsymbol{\mu},\, \boldsymbol{\rho}_\mathrm{u}]$ represent the long-term climatology (i.e., statistics) of the annual parameters $\btheta_n$ by defining their prior mean and spread. Given the multi-year mass-balance observations $\mathbf{y}$, we can infer the joint posterior via Bayes' rule:

\begin{equation}
    p(\btheta, \bpsi \mid \by)\ = \ \frac{p(\mathbf{y} \mid \btheta)p(\btheta,\bpsi)}{p(\mathbf{y})} \, ,
\end{equation}

where $p(\by \mid \btheta)$ is the likelihood, $p(\btheta,\bpsi)$ is the joint prior, and we refer to $p(\mathbf{y})$ as the hyperevidence. 

Alternatively, we can leverage the nested structure of hierarchical models by noting that this joint posterior can be decomposed into a product:

\begin{equation}
    p(\btheta,\bpsi \mid \by)\ = \ p(\btheta \mid \by,\bpsi)p(\bpsi \mid \by)
    \label{eq:factorisation}
\end{equation}

where

\begin{equation}
    p(\btheta \mid \by,\bpsi)\ =\ \frac{p(\by \mid \btheta, \bpsi)p(\btheta \mid \bpsi)}{p(\by \mid \bpsi)}
    \label{eq: p(theta|y, psi)}
\end{equation}

is the usual conditional posterior of interest, in which the prior hyperparameters $\bpsi$ are fixed and often implicit (e.g., Eq.~\eqref{eq:Bayes} for static parameters). Note that here $\bpsi$ does not include likelihood hyperparameters in the form of the observation error variances $\sigma^2_{y_i}$, which are assumed to be known. The observations are therefore conditionally independent of $\bpsi$ given $\btheta$, so the likelihood in Eq.~\eqref{eq: p(theta|y, psi)} simplifies to $p(\by \mid \btheta,\bpsi) \ = \ p(\by \mid \btheta)$.

To infer the new hyperposterior term, i.e., the marginal posterior for the hyperparameters, $p(\bpsi \mid \by)$ in Eq.~\eqref{eq:factorisation}, we once more apply Bayes' rule:

\begin{equation}
    p(\bpsi \mid \by)=\frac{p(\by \mid \bpsi)p(\bpsi)}{p(\mathbf{y})}
\end{equation}

where $p(\by \mid \bpsi)$ is the evidence \citep{mackay2003information} given by the generally intractable integral 

\begin{equation}
    p(\mathbf{y} \mid \bpsi) = \int p(\mathbf{y} \mid \btheta) p(\btheta \mid \bpsi) \, \mathrm{d}\btheta \label{eq:evidence}
\end{equation}

in which the fixed hyperparameters tend to be implicit in non-hierarchical settings; $p(\bpsi)$ is the hyperprior, i.e., the prior for the hyperparameters, and $p(\mathbf{y})$ is the aforementioned hyperevidence obtained analogously to Eq.~\eqref{eq:evidence} by integrating out the hyperparameters. Our final target is to obtain the marginal posterior for the parameters, which, using the sum and product rules of probability, is obtained as:

\begin{equation}
    p(\btheta \mid \by) = \int p(\btheta \mid \by,\bpsi)p(\bpsi \mid \by) \ \, \mathrm{d}\bpsi
    \label{eq: integral marginal posterior}
\end{equation}

This target marginal posterior can be seen as a kind of (infinite) weighted model average across conditional posteriors $p(\btheta \mid \by, \bpsi)$, where the weight of each model is defined by the choice of hyperparameters via $p(\bpsi \mid \by)$. To solve Eq.~\eqref{eq: integral marginal posterior}, we employ a two-level nested inference scheme following \citet{aalstad2026hier}. We optimise the hyperparameters to find the type-II MAP estimate $\boldsymbol{\widehat{\psi}}$ of these via Eq.~\eqref{eq:MAP2} in an outer loop, allowing us to evaluate the annual parameter posterior based on this learned climatological distribution.

\subsubsection{Temporal reparameterisation and non-centred formulation}
To better capture the physical behaviour of glacier mass balance across $N_\mathrm{y}$ distinct balance years indexed by $n=1,\dots,N_\mathrm{y}$, we model how the annual parameters $\btheta_n$ fluctuate around the climatological distribution encoded by the hyperparameters $\bpsi$. So as to decouple the annual parameters from the hyperparameter optimisation and maintain stable gradient propagation across the temporal hierarchy, we employ a non-centred parameterisation \citep{papaspiliopoulos2007general}.

We map the annual parameters $\btheta_n$ to a set of standardised latent variables $\boldsymbol{\eta}_n$ through the deterministic transformation:

\begin{equation}
    \btheta_n \ = \boldsymbol{\mu}+\boldsymbol{\rho} \odot\boldsymbol{\eta}_n
    \label{eq: non central}
\end{equation}

where the vector $\boldsymbol{\mu}$ contains the climatological prior means of the transformed (unconstrained) annual parameters $\btheta_n$, the vector $\boldsymbol{\rho}=\mathrm{softplus}(\boldsymbol{\rho}_\mathrm{u})$ contains the climatological prior standard deviations of the annual parameters $\btheta_n$ that represent the interannual variability of the parameters from their mean $\boldsymbol{\mu}$, $\boldsymbol{\eta}_n$ represents the standardised latent deviation for balance year $n$, and $\odot$ denotes the element-wise product. In practice, we infer unconstrained hyperparameters $\bpsi$ in the form of $\boldsymbol{\mu}$ and $\boldsymbol{\rho}_\mathrm{u}$ (rather than the strictly positive standard deviation $\boldsymbol{\rho}>\mathbf{0}$). The latter is then mapped back to the climatological standard deviation $\boldsymbol{\rho}$ via the $\mathrm{softplus}(\cdot)$ transform as shown in Table~\ref{tab:parameters} \citep{Murphy2023}. As such, we reparameterise the hierarchical conditional prior $p(\btheta \mid \bpsi)$ in terms of a standard normal distribution over the annual latent variables $p(\boldsymbol{\eta}_n) = \mathcal{N}(\mathbf{0}, \mathbf{I})$, which is independent of the hyperparameters $\bpsi$.  %

To obtain conditional (type-I) MAP estimates of the annual latent variables, the hyperparameters $\bpsi$ are fixed and we target the conditional posterior of these latents

\begin{equation}
 p(\boldsymbol{\eta} \mid \mathbf{y}, \bpsi) = \frac{p(\mathbf{y} \mid \boldsymbol{\eta}, \bpsi)p(\boldsymbol{\eta})}{p(\mathbf{y} \mid \bpsi)} \propto p(\mathbf{y} \mid \boldsymbol{\eta},\bpsi)p(\boldsymbol{\eta}) 
 \label{eq: latent cond post}
\end{equation}

In order to find the MAP estimate $\boldsymbol{\widehat{\eta}}$, we minimise the negative logarithm of Eq.~\eqref{eq: latent cond post}, which yields our inner loop loss function  $\mathcal{L}_{\mathrm{inner}}(\boldsymbol{\eta} \mid \bpsi)$ as:

\begin{equation}
    \mathcal{L}_{\mathrm{inner}}(\boldsymbol{\eta} \mid \bpsi) \ = \ \sum_{i=1}^{N_\mathrm{o}}\Bigg[\frac{\left(y_i - \mathcal{G}_i(\btheta_n(\boldsymbol{\eta}_n, \bpsi))\right)^2}{2\sigma_{y_i}^2}\Bigg] \ + \ \sum_{n=1}^{N_\mathrm{y}} \sum_{j=1}^{3} \Bigg[\frac{\eta_{n,j}^2}{2}\Bigg]
\end{equation}

where $y_i$ is the observed mass balance in balance window $i$ and $\mathcal{G}_i(\btheta_n(\boldsymbol{\eta}_n, \bpsi))$ is the predicted mass balance from the forward model in the same window.

To estimate the MAP of the latents, we optimise the inner loss function:

\begin{equation}
    \boldsymbol{\widehat{\eta}} \ = \ \arg\!\min_{\boldsymbol{\eta}} \mathcal{L}_{\mathrm{inner}}(\boldsymbol{\eta} \mid \bpsi)
\end{equation}

for which we utilise the L-BFGS optimiser configured with a learning rate of $1.0$, a history size of $100$ updates, and a strong-Wolfe line search, with at most $20$ iterations per outer-loop evaluation, warm-started from the previous $\boldsymbol{\widehat{\eta}}$. Upon convergence, we evaluate the Hessian matrix $\mathbf{H}$ of the inner loss with respect to the latent variables to quantify local posterior curvature:

\begin{equation}
    \mathbf{H} \ = \ \nabla^2_{\boldsymbol{\eta}} \mathcal{L}_{\mathrm{inner}}(\boldsymbol{\eta} \mid \bpsi)\big|_{\boldsymbol{\eta}=\boldsymbol{\widehat{\eta}}}  
\end{equation}

which is a $3N_\mathrm{y}\times 3N_\mathrm{y}$ matrix. Since the conditional posterior of latents factorises across balance years, this Hessian is a block-diagonal matrix, made up of the $3\times 3$ Hessians of the latents for each year $\mathbf{H}_n$. This block structure greatly speeds up the Hessian evaluation, which is otherwise expensive for large matrices. 

\subsubsection{Outer loop: hyperMAP via Laplace approximation}
In the outer loop, we optimise the marginal posterior of the hyperparameters $p(\bpsi \mid \mathbf{y}) \propto p(\mathbf{y} \mid \bpsi)p(\bpsi)$. Evaluating the evidence $p(\mathbf{y} \mid \bpsi)$ requires integrating out the latent variables:

\begin{equation}
    p(\mathbf{y} \mid \bpsi) \ \propto \ \int \exp\left(-\mathcal{L}_{\mathrm{inner}}(\boldsymbol{\eta} \mid \bpsi)\right) \, \mathrm{d}\boldsymbol{\eta} \label{eq:GI}
\end{equation}

We approximate the integral by taking a second-order Taylor expansion of $\mathcal{L}_{\mathrm{inner}}(\boldsymbol{\eta} \mid \bpsi)$ around the converged MAP $\widehat{\boldsymbol{\eta}}$:

\begin{equation}
    \mathcal{L}_{\mathrm{inner}}(\boldsymbol{\eta} \mid \bpsi) \ \approx \ \mathcal{L}_{\mathrm{inner}}(\widehat{\boldsymbol{\eta}} \mid \bpsi) + \frac{1}{2} (\boldsymbol{\eta} - \widehat{\boldsymbol{\eta}})^\mathrm{T} \mathbf{H} (\boldsymbol{\eta} - \widehat{\boldsymbol{\eta}})
\end{equation}

Using this approximation to solve the resulting Gaussian integral in Eq.~\eqref{eq:GI} yields the following approximation of the log-evidence:

\begin{equation}
    \log(p(\mathbf{y}\mid\boldsymbol{\psi})) \approx -\mathcal{L}_\mathrm{inner}\left(\boldsymbol{\widehat{\eta}} \mid \bpsi \right) -\frac{1}{2}\log\det\left(\mathbf{H}\right) + c,
\end{equation}
where $c$ lumps together constant terms that do not depend on $\bpsi$. Taking the negative logarithm of the hyperposterior $p(\bpsi \mid \mathbf{y})$ defines our outer loss function $\mathcal{L}_{\mathrm{outer}}(\bpsi)$ using the Laplace-approximated evidence:

\begin{equation}
    \mathcal{L}_{\mathrm{outer}}(\bpsi) \ = -\log(p(\by \mid \bpsi))-\log(p(\bpsi)) + \log(p(\by)) \approx \ \mathcal{L}_\mathrm{inner}\left(\boldsymbol{\widehat{\eta}} \mid \bpsi \right) + \frac{1}{2}\log\det\left(\mathbf{H}\right) - \log p(\bpsi)+c,
\end{equation}

where $-\log p(\bpsi)$ represents the hyperprior penalty terms for $\boldsymbol{\mu}$ and $\boldsymbol{\rho}_\mathrm{u}$. Here too, the global hyperparameters are estimated with the L-BFGS optimiser (learning rate $1.0$, history size $10$, strong-Wolfe line search, gradient tolerance $10^{-5}$), and the evaluation with the lowest outer loss is kept. The hyperparameters that minimise the outer loss define our type-II MAP estimate:

\begin{equation}
    \boldsymbol{\widehat{\psi}} \ = \ \arg\!\min_{\bpsi} \mathcal{L}_{\mathrm{outer}}(\bpsi) \label{eq:MAP2}
\end{equation}

The updated hyperparameters $\bpsi$ are passed back to initialise the next iteration of the inner loop, continuing until joint convergence is achieved. Henceforth, we refer to the type-II MAP estimate $\boldsymbol{\widehat{\psi}}$ as the hyperMAP estimate for clarity to avoid confusion with the (type-I) MAP estimates $\boldsymbol{\widehat{\eta}}$ and $\boldsymbol{\widehat{\theta}}$.

\subsubsection{Laplace-based particle batch smoother}
\label{subsubsec: lapbs}
Particle methods \citep{vanleeuwen2019}, also known as sequential Monte Carlo methods \citep[e.g.,][]{Murphy2023}, are ensemble-based (Monte Carlo) methods that rely on importance sampling as their key inference mechanism. They assign weights to each ensemble member, referred to as a particle,  according to its posterior probability density and the density of the proposal distribution \citep{mackay2003information}. Thereby, importance sampling is used to estimate expectations with respect to the intractable posterior $p(\btheta \mid \mathbf{y})$ by sampling from a simpler proposal distribution $q(\btheta)$. With (annual or static) parameters $\boldsymbol{\theta}$, such posterior expectations take the form:

\begin{equation}
    E[u(\btheta) \mid \mathbf{y}] = \int u(\btheta)\, p(\btheta \mid \mathbf{y})\, \mathrm{d}\btheta ,
    \label{eq:expectation}
\end{equation}

where $u(\boldsymbol{\theta})$ is some function of the parameters. For example, setting this function to the identity or the forward model yields the posterior mean over parameters or predicted observations, respectively. Self-normalised importance sampling with $N_\mathrm{e}$ particles $\btheta_i \sim q(\btheta)$ approximates this expectation as \citep{Rainforth2020}

\begin{equation}
    E[u(\btheta) \mid \mathbf{y}] \approx \sum_{i=1}^{N_\mathrm{e}} w_i\, u(\btheta_i) ,
    \label{eq:expectation_static} 
\end{equation}

where $w_i$ are the normalised weights

\begin{equation}
    w_i = \frac{\widetilde{w}_i}{\sum_{k=1}^{N_\mathrm{e}} \widetilde{w}_k} ,
    \label{eq:normalised_weights} 
\end{equation}

which sum to one and represent probability mass through $\widetilde{w}_i$, which are the unnormalised weights

\begin{equation}
    \widetilde{w}_i = \frac{p(\mathbf{y} \mid \btheta_i)\, p(\btheta_i)}{q(\btheta_i)} .
    \label{eq:unnormalised_weights}
\end{equation}

The particle batch smoother \citep[PBS;][]{Margulis2015} is a widely used particle scheme in cryospheric data assimilation that applies the particle approximation across long (typically $>1$ year) smoothing windows. In the PBS, the proposal is set to the prior, so the weights reduce to a normalised likelihood. However, with big or informative data as well as in higher-dimensional parameter spaces, a few particles receive almost all the weight, which results in a failure known as particle degeneracy or ensemble collapse \citep{aalstad2026gmd} that can be diagnosed via the effective sample size

\begin{equation}
    N_\mathrm{eff}=\biggl(\sum_{k=1}^{N_\mathrm{e}} w_k^2\biggr)^{-1} \, , \label{eq:neff} 
\end{equation}
where $N_\mathrm{eff}=1$ indicates complete degeneracy, and $N_\mathrm{eff}\approx N_\mathrm{e}$ is a sign of a healthy, diverse particle ensemble \citep{Elvira2022}. 

To mitigate this, following \citet{Schillings2020}, we use the Gaussian obtained via the Laplace approximation as the proposal $q(\boldsymbol{\theta})=\mathcal{N}(\boldsymbol{\theta}\mid\boldsymbol{\widehat{\theta}},\boldsymbol{\Sigma})$, which is closer to the optimal proposal as it generally covers more of the high-probability region of the posterior. We refer to this hybrid gradient-based particle scheme as the Laplace-based particle batch smoother (LaPBS).

For static inference, we simply use the Laplace approximation of the static parameter posterior as the proposal for the LaPBS. For hierarchical inference, we fix the climatological mean and spread at their hyperMAP estimates and use Eq.~\eqref{eq: non central} to define the parameters for each year. Further, we use the Laplace approximation of the year-specific parameter posterior as the proposal distribution for the LaPBS in each year. For years without observations, the annual posterior reverts to the fitted climatological distribution. 

\subsection{Evaluation}
To evaluate the performance of the different approaches compared in each experiment, we use the Continuous Ranked Probability Score \citep[CRPS;][]{gneiting2005calibrated}. This score is widely used for probabilistic verification to evaluate the performance of the entire approximate posterior distribution rather than just a point estimate \citep{aalstad2026gmd}. It is based on a comparison to a reference ground truth, which here is the noisy synthetic or observed glacier-wide mass balance for each glacier. We compute the CRPS separately for the calibration (train) and validation (test) periods, so as to help gauge the performance of the different approaches in both observed and unobserved periods.

The CRPS is defined as \citep{gneiting2005calibrated}:

\begin{equation}
    \mathrm{CRPS}(P,x^{\star})=\int [P(x)-H(x-x^{\star})]^2 \ \mathrm{d}x,
\end{equation}
where $P(x)=\int_{-\infty}^xp(x^{'}) \mathrm{d}x^{'}$ is the cumulative distribution function of the uncertain variable or parameter $x$ of interest with (prior or posterior) density $p(x)$, $x^{\star}$ is the reference truth value, and $H(x-x^{\star})$ is the Heaviside function, which is 1 if $x \geq x^{\star}$ and 0 otherwise.  The CRPS is a non-negative score with an optimal value of 0 indicating perfect agreement with the reference. It reduces to the absolute error in the special case of degenerate (deterministic) predictions. 

\section{Experiments}
\begin{figure}
    \centering
    \includegraphics[width=\linewidth]{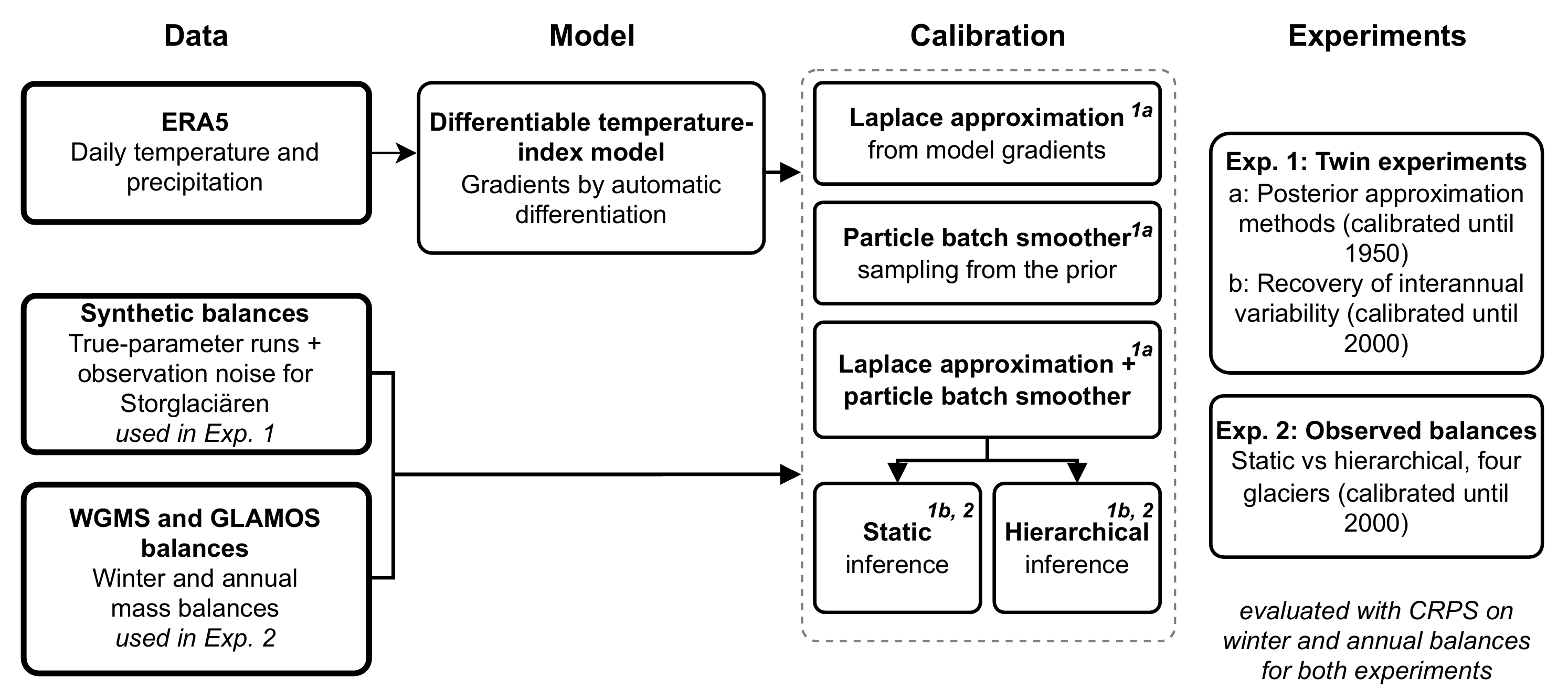}
    \caption{Overview of the study. Labels indicate the experiments in which each calibration method is used. Experiment~1 (twin experiments) uses noisy synthetic balances for Storglaci\"aren to compare the particle batch smoother with either the prior or a Laplace approximation as the proposal distribution, and the Laplace approximation alone, and to assess recovery of year-to-year parameter variability. Experiment~2 compares static and hierarchical inference for four glaciers using glacier-wide observations from WGMS and GLAMOS (Table~\ref{tab:glaciers}). Temperature and precipitation forcings are derived from ERA5. }

    \label{fig:overview} 
\end{figure}

We conducted two experiments to evaluate the proposed calibration framework. Experiment~1 consists of twin experiments on Storglaci\"aren with synthetic mass-balance observations. First, we tested how well parameters are recovered with and without gradient information for static inference (Experiment~1a). With a short calibration record, we also tested whether particle reweighting recovers the parts of the posterior that the Laplace approximation misses. We then compared static and hierarchical inference (Experiment~1b). Building on Experiment~1, Experiment~2 applies static and hierarchical inference using real observations of glacier-wide mass balance on four glaciers in Scandinavia and the Swiss Alps (Fig.~\ref{fig:overview}). In Experiment~1a, the calibration period ends in 1950, i.e., 10 years of winter and annual balances, and the validation period covers 1951--2025. In Experiments~1b and 2, the calibration period ends in 2000 and the validation period covers 2001--2025 in Experiment~1b and 2001 to the end of each observation record (2023 or 2024) in Experiment~2.

\subsection{Twin experiments}
\subsubsection{Comparing the particle batch smoother, Laplace approximation, and LaPBS}
\label{subsubsec: compare three methods}

To compare the three methods, we generated synthetic winter and annual mass-balance observations for Storglaci\"aren over 85 balance years. Meteorological forcing was obtained from the ERA5 grid cell nearest to the glacier's centre point (RGI \texttt{cenlon}, \texttt{cenlat}). To generate a synthetic truth, the model was run with fixed true parameters of $f = 3.70$~mm~w.e.~K$^{-1}$~d$^{-1}$, $k_\mathrm{p} = 2.30$, and $T_{\mathrm{bias}} = 0.57$~K, the rounded hyperMAP climatological medians for Storglaci\"aren in Experiment~2 (Table~S1; Fig.~\ref{fig: pairwise for three parameters}). Independent Gaussian noise with a standard deviation of 0.3~m~w.e. (winter) and 0.4~m~w.e. (annual) was added to the synthetic truth to mimic observation error. These values were also used as observation-error standard deviations $\sigma_{y_i}$ in the likelihood. With few observations, equifinality may leave the parameters poorly constrained and the posterior non-Gaussian. We therefore test whether LaPBS improves upon the Laplace approximation in this setting. For this, we ran the LaPBS and PBS with 300 particles, and the results from these schemes are compared with a costly benchmark PBS posterior with $10^6$ particles. The prior is defined in Table~\ref{tab:parameters}. Observations up to 1950 were used for calibration and the rest for validation.

\subsubsection{Recovery of interannual parameter variability}

Temperature-index-based glacier surface mass-balance models simplify complex processes related to radiation, turbulent fluxes, wind redistribution, and forcing biases that vary from year to year and lump them into model parameters \citep{hock2003temperature}. Previous calibration studies have generally assumed a single static (i.e., time-invariant) parameter set for all years \citep{rounce2020quantify, rounce2023global, sjursen2023calibration, sjursen2025application}, corresponding to complete pooling \citep{McElreath2020,aalstad2026hier}. In contrast, calibrating each year independently, corresponding to no pooling, works well for years with data \citep{cao2025}, but does not constrain parameters for years without observations \citep{aalstad2026hier}. Hierarchical inference with partial pooling across years has recently been shown to outperform both complete and no pooling for glacier mass-balance reanalysis \citep{aalstad2026hier}. In this experiment, we test whether the gradient-based framework can be used for hierarchical inference to recover hyperparameters in the form of the climatological mean and year-to-year spread of the parameters, as well as the parameters of individual years, in a twin experiment where the synthetic truth is based on known annually varying parameters.

Synthetic winter and annual mass-balance observations were generated for Storglaci\"aren with the same meteorological forcing and measurement noise as in Section~`\nameref{subsubsec: compare three methods}'. Instead of a single parameter set, the true parameters were varied from year to year as:

\begin{equation}
    \btheta_n^\star = \boldsymbol{\mu}^\star + \boldsymbol{\rho}^\star \odot \boldsymbol{\eta}_n^\star
    \label{eq: noise_generation}
\end{equation}

where true latents are drawn from a standard normal distribution $\boldsymbol{\eta}_n^\star \sim \mathcal{N}(\mathbf{0}, \mathbf{I})$. The true climatological mean $\boldsymbol{\mu}^\star$ was set to the true parameter values used in Experiment~1a, and the climatological standard deviations were $\boldsymbol{\rho}^\star = (0.16, 0.16, 0.35)$ for $\log(f)$, $\log(k_\mathrm{p})$, and $T_{\mathrm{bias}}$ in K, respectively. Hierarchical inference (Section~`\nameref{subsubsec: hierarichal}') obtains hyperMAP estimates of $\boldsymbol{\mu}$ and $\boldsymbol{\rho}$ while inferring annual parameter values using LaPBS. Observations up to 2000 were used for calibration and the rest for validation. No observations are assimilated during validation, so during this period, the posterior for annual parameters reverts to the fitted climatological distribution via hierarchical inference. Static inference, which assumes time-invariant parameters, is included as a reference to illustrate the effects of neglecting interannual variability.

\subsection{Real-world application on four glaciers}
To assess the utility of LaPBS for calibrating model parameters with real glacier-wide mass-balance data, we used WGMS observations for Nigardsbreen, Silvretta, and Storglaci\"aren, and GLAMOS observations for Grosser Aletsch, the four glaciers described in Section~`\nameref{subsec: study area}'. We applied both static inference with complete pooling and hierarchical inference with partial pooling. As in the twin experiments, observation-error standard deviations $\sigma_{y_i}$ were set to 0.3~m~w.e. for winter balance and 0.4~m~w.e. for annual balance. However, start and end dates were unavailable for some observations. For these cases, we assigned the measurement start date as the previous year's end date when available, or as 1 October otherwise. We assigned 16 May as the end date for winter-balance measurements and 30 September as the end date for annual-balance measurements. To account for the additional uncertainty introduced by these assumptions, observations with missing dates were assigned larger uncertainties of 0.6~m~w.e. for winter balance and 0.8~m~w.e. for annual balance.

\section{Results}

\subsection{Twin experiments}
\subsubsection{Comparing the PBS, Laplace approximation, and LaPBS}
\label{subsubsec: results three methods}
For Experiment~1a (Section~`\nameref{subsubsec: compare three methods}') we used synthetic data generated with known static parameters, and calibration used observations up to 1950 (Table~\ref{tab:crps_synthetic}). We compared the three methods (PBS, Laplace approximation (LA), and LaPBS), each using $300$ particles, against a benchmark posterior obtained with $10^6$ prior particles. All methods improved on the specified prior during validation. Winter CRPS decreased from $0.73$ to $0.17$~m~w.e., and annual CRPS decreased from $1.00$ to $0.30$--$0.32$~m~w.e. (Table~\ref{tab:crps_synthetic}). The PBS using the prior as the proposal failed to recover the parameter medians and the posterior spread of the benchmark: the $95\%$ intervals for $f$, $k_\mathrm{p}$, and $T_{\mathrm{bias}}$ were $1.51$--$3.81$ versus $2.64$--$7.24$~mm~w.e.~K$^{-1}$~d$^{-1}$, $2.04$--$2.36$ versus $1.88$--$2.46$, and $-1.13$ to $3.13$ versus $-2.98$ to $1.50$~K, respectively. On the other hand, using the Laplace approximation as the proposal improved performance by placing particles close to the true posterior, as indicated by the benchmark, which enabled the hybrid LaPBS to recover the median and most of the spread of the parameter distribution. Modelled winter and annual mass balances closely followed the synthetic observations under all three methods (Fig.~S1). Although the Laplace approximation improved upon the standard PBS with the prior as the proposal, it missed the upper tail of $T_{\mathrm{bias}}$ ($0.94$ versus $1.50$~K; Table~\ref{tab:crps_synthetic}). Applying importance sampling as an additional step through the LaPBS partly recovered this tail ($1.22$ versus $1.50$~K), providing a safeguard against a fully Gaussian Laplace approximation.

\begin{figure}
    \centering
    \includegraphics[width=\linewidth]{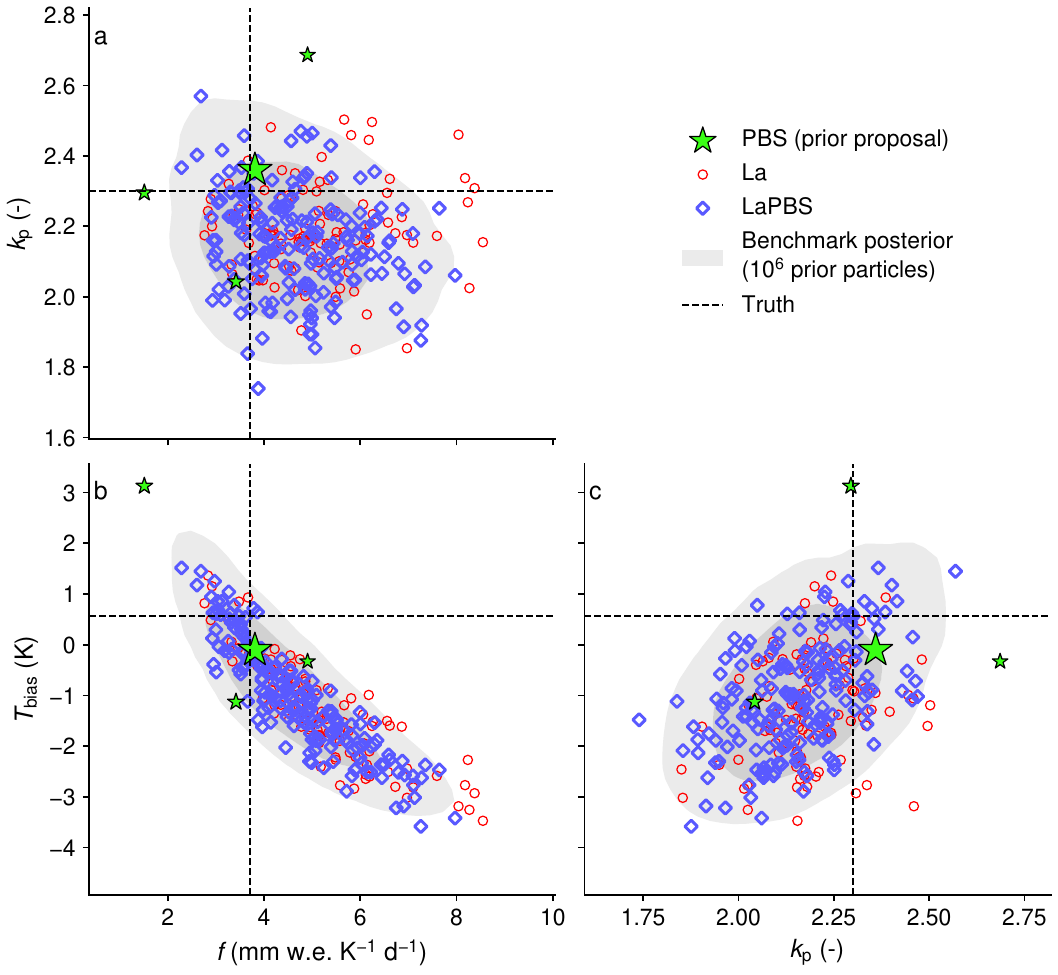} 
    \caption{Pairwise joint posterior distributions for the static model parameters in the Storglaci\"aren static inference twin experiment (Experiment~1a): (a) $f$ vs $k_\mathrm{p}$, (b) $f$ vs $T_{\mathrm{bias}}$, and (c) $k_\mathrm{p}$ vs $T_{\mathrm{bias}}$. Grey regions show the benchmark posterior from $10^6$ prior particles (dark grey 68\%, light grey 95\%). Markers show samples of the Laplace approximation (LA) and the Laplace-based particle batch smoother (LaPBS). Stars indicate the four particles retained after resampling by the particle batch smoother (PBS) with the prior as proposal, with star size increasing with the number of times each was selected; one particle was selected $272$ out of $300$ times. The prior is shown in Fig.~S2 of the supplement.}
    \label{fig: pairwise for three parameters}
\end{figure}

Even though the PBS with the prior as proposal performed similarly in terms of CRPS, its results relied solely on one effective particle ($N_\mathrm{eff}=1$, Eq.~\eqref{eq:neff}) out of an ensemble size of $N_\mathrm{e}=300$, corresponding to a diversity ratio of only $N_\mathrm{eff}/N_\mathrm{e}=0.33\%$ \citep{aalstad2026gmd} (Figs.~\ref{fig: pairwise for three parameters} and S2). Therefore, these results were biased, illustrating that basic particle methods can struggle to efficiently infer the true parameter values used to generate the synthetic observations with well-calibrated uncertainty. On the other hand, the Laplace-based proposal avoided particle degeneracy, resulting in an effective sample size of 267 out of 300 particles (89\%) and 188 unique particles after resampling. This resulted in LaPBS achieving stable posterior medians of the model parameters from as few as 100 particles, which was not the case for PBS with the prior as proposal, whose medians varied strongly between seeds up to 20,000 particles, the largest number tested (Fig.~S3). Thus, for this low-dimensional static synthetic experiment, the Laplace approximation helps provide an effective proposal distribution through the LaPBS.

\begin{table}
\centering
\caption{CRPS (m w.e.) of glacier-wide winter and annual mass balances (top) and posterior parameter estimates (bottom) in the twin experiment on Storglaci\"aren with static inference (Experiment~1a), comparing inference methods. CRPS is computed against the noisy synthetic observations (noise standard deviation 0.3~m~w.e. for winter and 0.4~m~w.e. for annual balances). $n$ is the number of balance windows in each period. Observations up to 1950 were used for calibration and from 1951--2025 for validation. Lower CRPS values, corresponding to a probabilistic generalisation of absolute error, are better. Parameter estimates are posterior medians with 95\% intervals in parentheses; $N_\mathrm{eff}$ is the effective sample size out of 300 particles ($10^6$ for the benchmark). The true values are $f=3.70$~mm~w.e.\,K$^{-1}$\,d$^{-1}$, $k_\mathrm{p}=2.30$, and $T_\mathrm{bias}=0.57$~K.}
\label{tab:crps_synthetic}
\small
\begin{tabular}{lcccc}
\toprule
 & \multicolumn{2}{c}{Calibration} & \multicolumn{2}{c}{Validation} \\
\cmidrule(lr){2-3}\cmidrule(lr){4-5}
Method & Winter & Annual & Winter & Annual \\
 & ($n = 10$) & ($n = 10$) & ($n = 75$) & ($n = 75$) \\
\midrule
\csname @@input\endcsname tables/crps_synthetic.tex 
\midrule
 & $f$ & $k_\mathrm{p}$ & $T_\mathrm{bias}$ & $N_\mathrm{eff}$ \\
 & (mm w.e.\,K$^{-1}$\,d$^{-1}$) & (--) & (K) & \\
\midrule
\csname @@input\endcsname tables/params_synthetic.tex 
\bottomrule
\end{tabular}
\end{table}

\subsubsection{Recovery of interannual parameter variability}
\begin{figure}
    \centering
    \includegraphics[width=\linewidth]{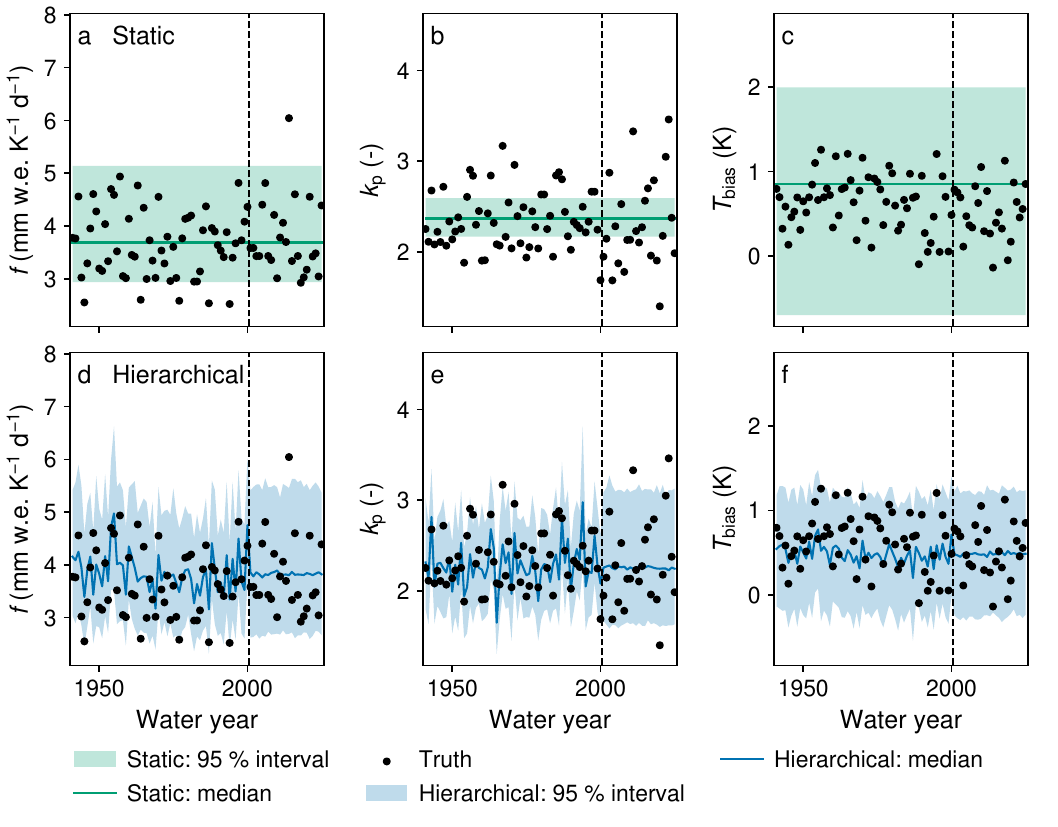}
    \caption{Recovery of interannual parameter variability in the Storglaci\"aren twin experiment (Experiment~1b). Posterior estimates of (a, d) the degree-day factor ($f$), (b, e) the precipitation factor ($k_\mathrm{p}$), and (c, f) the temperature bias ($T_{\mathrm{bias}}$) for each year using static (top) and hierarchical (bottom) inference. Lines show posterior medians, shading the $95\%$ credible interval, and the dots are the true parameters used to generate the synthetic observations. Observations up to 2000 were used for calibration; the black dashed line marks the end of the calibration period.}
    \label{fig: synthetic recovery hierarichal}
\end{figure}

In Experiment~1a, the 95\% intervals of all three methods contained the true time-invariant parameters. However, time-invariant model parameters, especially those related to forcing error, are unlikely to always provide a good representation of real-world glacier mass balance. In this experiment, we therefore generated synthetic mass-balance observations using annually varying true parameters. Using $N_\mathrm{e}=300$ particles, hierarchical inference with LaPBS achieved a CRPS of 0.14~m~w.e. for winter balances and 0.17~m~w.e. for annual balances during the calibration period. During validation, the CRPS increased to 0.32~m~w.e. for winter balance and 0.40~m~w.e. for annual balance. Fig.~\ref{fig: synthetic recovery hierarichal}d--f shows that, under hierarchical inference, the inferred annual parameters captured the imposed interannual variability during the calibration period. The 95\% credible intervals indicate that uncertainty is well calibrated, as they contained the true annual values in 98\%, 93\%, and 100\% of calibration years for $f$, $k_\mathrm{p}$, and $T_{\mathrm{bias}}$, respectively. Since no data were available during the validation period to constrain the model parameters, the annual parameter distribution reverted to a climate-informed prior distribution based on the hyperMAP \citep{aalstad2026hier}.

In comparison, the median parameter values estimated by static inference were similar to the climatological medians inferred by hierarchical inference. The static median estimates were $f=3.69$~mm~w.e.~K$^{-1}$~d$^{-1}$, $k_\mathrm{p}=2.37$, and $T_{\mathrm{bias}}=0.86$~K, compared with hierarchical climatological medians of $f=3.83$~mm~w.e.~K$^{-1}$~d$^{-1}$, $k_\mathrm{p}=2.25$, and $T_{\mathrm{bias}}=0.49$~K. However, the static posterior distribution for $k_\mathrm{p}$ was substantially narrower than the distribution of annual parameters inferred under hierarchical inference (Fig.~\ref{fig: synthetic recovery hierarichal}). As a result, the static intervals contained the true annual values in 92\% of years for $f$, but only 43\% of years for $k_\mathrm{p}$, a symptom of overconfident inference.

\begin{figure}
    \centering
    \includegraphics[width=\linewidth]{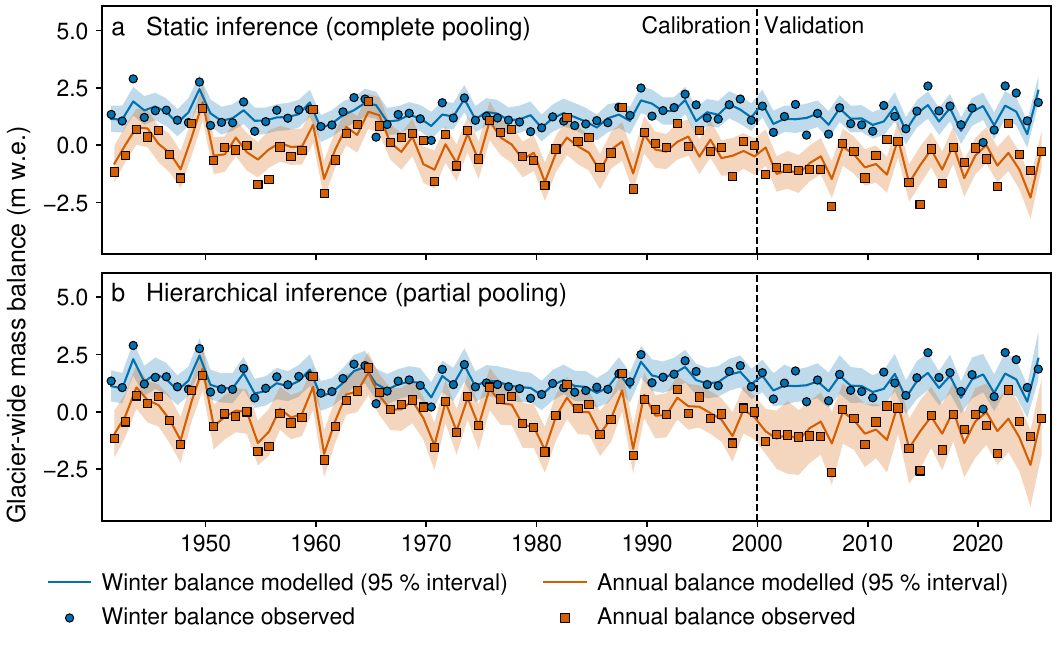}
    \caption{Comparison of predictions in Experiment~1b from (a) static and (b) hierarchical inference. Synthetic observations of winter and annual mass balance were generated with annually varying parameters, and were assimilated until 2000 (black dashed line) during calibration. Solid orange and blue lines show posterior median annual and winter mass balance, respectively, and shading indicates the $95\%$ posterior predictive interval including observation noise.}
    \label{fig: time series for synthetic static hierarichal}
\end{figure}

This difference is also evident in the posterior distributions (Table~\ref{tab:crps_twin_static_hierarchical}; Fig.~\ref{fig: time series for synthetic static hierarichal}). Static inference achieved CRPS values of $0.20$~m~w.e. for winter balance and $0.32$~m~w.e. for annual balance during calibration, which increased to $0.32$~m~w.e. and $0.42$~m~w.e., respectively, during validation. The $95\%$ posterior predictive interval, including observation noise, covered $72\%$ of winter-balance observations and $76\%$ of annual-balance observations during validation under static inference, compared with $84\%$ and $92\%$, respectively, under hierarchical inference. This low coverage indicates that static inference produces overly narrow predictive intervals and underestimates uncertainty, resulting in overconfident mass-balance predictions.

\begin{table}
\centering
\caption{Mean Continuous Ranked Probability Score (CRPS, m w.e.), a probabilistic generalisation of mean absolute error, of glacier-wide winter and annual mass balances, and parameter medians, in the twin experiment on Storglaci\"aren with time-varying parameters, for static and hierarchical inference with the Laplace-based particle batch smoother (LaPBS). The mean CRPS is computed against the noisy synthetic observations (noise standard deviation 0.3~m~w.e. for winter and 0.4~m~w.e. for annual balances). $n$ is the number of balance years in each period. The best (i.e., lower CRPS) score in each CRPS column is in bold; ties are not marked. Parameter medians are the static posterior medians and the hierarchical climatological medians; the true climatological medians are $f=3.70$~mm~w.e.\,K$^{-1}$\,d$^{-1}$, $k_\mathrm{p}=2.30$, and $T_\mathrm{bias}=0.57$~K.}
\label{tab:crps_twin_static_hierarchical}
\small
\begin{tabular}{lccccccc}
\toprule
 & \multicolumn{3}{c}{Parameter median} & \multicolumn{2}{c}{Calibration CRPS} & \multicolumn{2}{c}{Validation CRPS} \\
\cmidrule(lr){2-4}\cmidrule(lr){5-6}\cmidrule(lr){7-8}
Method & $f$ & $k_\mathrm{p}$ & $T_\mathrm{bias}$ & Winter & Annual & Winter & Annual \\
 & (mm\,w.e.\,K$^{-1}$\,d$^{-1}$) & (--) & (K) & ($n = 60$) & ($n = 60$) & ($n = 25$) & ($n = 25$) \\
\midrule
\csname @@input\endcsname tables/crps_twin_static_hierarchical.tex 
\bottomrule
\end{tabular}
\end{table}

\subsection{Real-world application on four glaciers}
\label{subsec: real world}

\begin{figure}
    \centering
    \includegraphics[width=\linewidth]{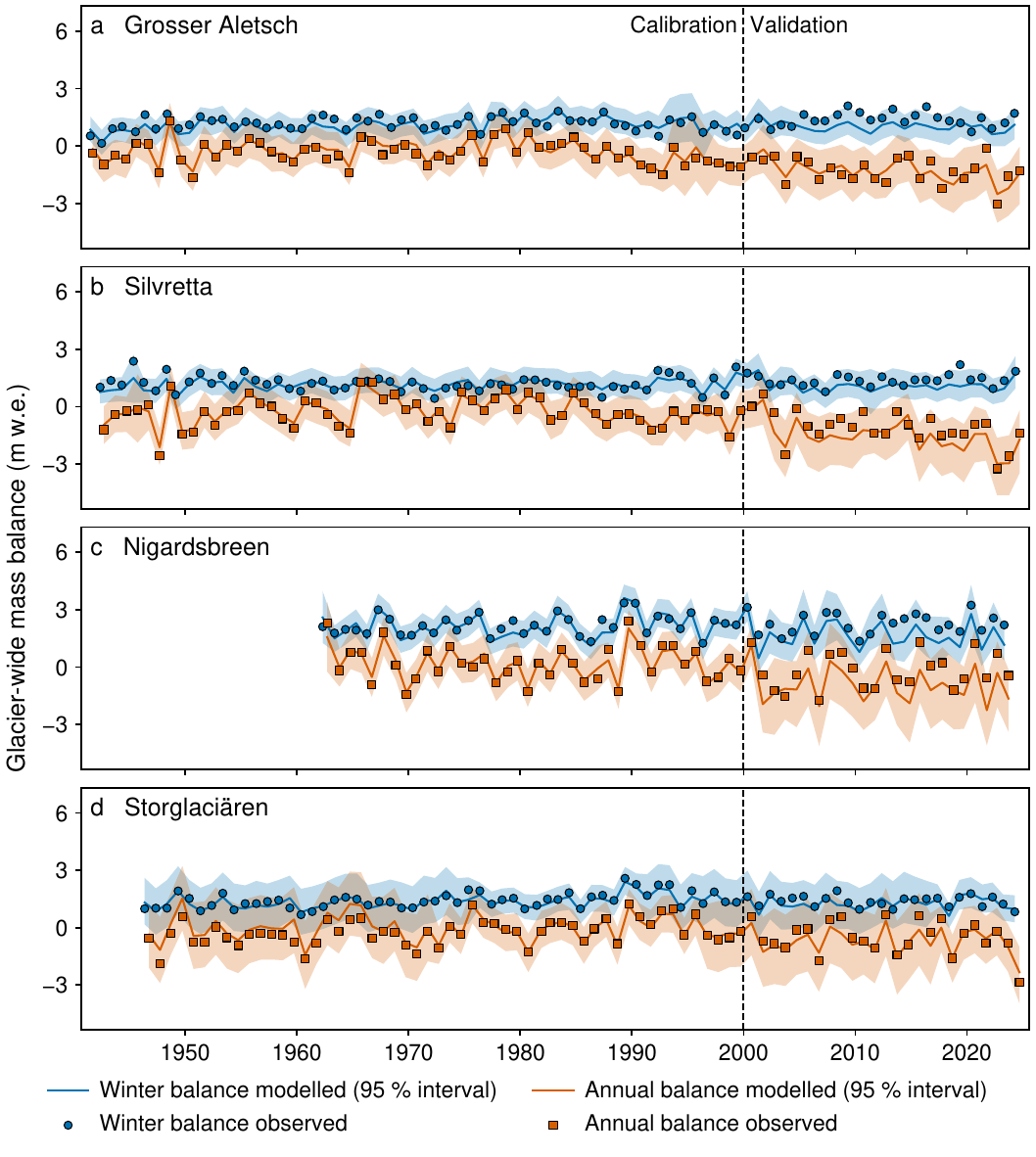}
    \caption{Winter and annual mass-balance predictions for (a) Grosser Aletsch, (b) Silvretta, (c) Nigardsbreen, and (d) Storglaci\"aren obtained using hierarchical inference and glacier-wide observations from WGMS and GLAMOS. Observations until 2000 (black dashed line) were assimilated during calibration. Solid orange and blue lines show posterior median annual and winter mass balance, respectively, and shading indicates the $95\%$ posterior predictive interval including observation noise.}
    \label{fig: Comparison between glaciers hierarichal.}
\end{figure}

After evaluating the ability of static and hierarchical inference to recover model parameters and their associated uncertainty in the twin experiments, we applied both methods to glacier-wide observations from Grosser Aletsch, Silvretta, Nigardsbreen, and Storglaci\"aren (Figs.~\ref{fig: Comparison between glaciers hierarichal.} and S4; fitted hyperparameters in Table~S1). Overall, both methods improved predictive performance relative to the prior for winter and annual mass balance. However, for the overall mean across the four glaciers, hierarchical inference achieved lower CRPS values than static inference during both calibration and validation (Table~\ref{tab:crps_static_hierarchical}; Fig.~S5). Static inference achieved overall CRPS values of $0.20$~m~w.e. for winter balance and $0.26$~m~w.e. for annual balance during calibration, compared with $0.15$~m~w.e. and $0.17$~m~w.e., respectively, for hierarchical inference. During validation, the corresponding overall CRPS values were $0.30$~m~w.e. for winter balance and $0.38$~m~w.e. for annual balance under static inference, compared with $0.29$~m~w.e. and $0.36$~m~w.e., respectively, under hierarchical inference. During validation, hierarchical inference improved CRPS for annual balances at Silvretta and Nigardsbreen, and for winter balances at Grosser Aletsch and Nigardsbreen, whereas static inference scored slightly better for winter balances at Silvretta and Storglaci\"aren, and for annual balances at Grosser Aletsch and Storglaci\"aren. The lower validation coverage obtained with static inference ($81\%$ and $80\%$ of winter and annual balances, against a nominal $95\%$) indicates that its posterior predictive intervals are too narrow for years not used in calibration, while its higher CRPS reflects a less accurate predictive distribution overall.

\begin{figure}
    \centering
    \includegraphics[width=\linewidth]{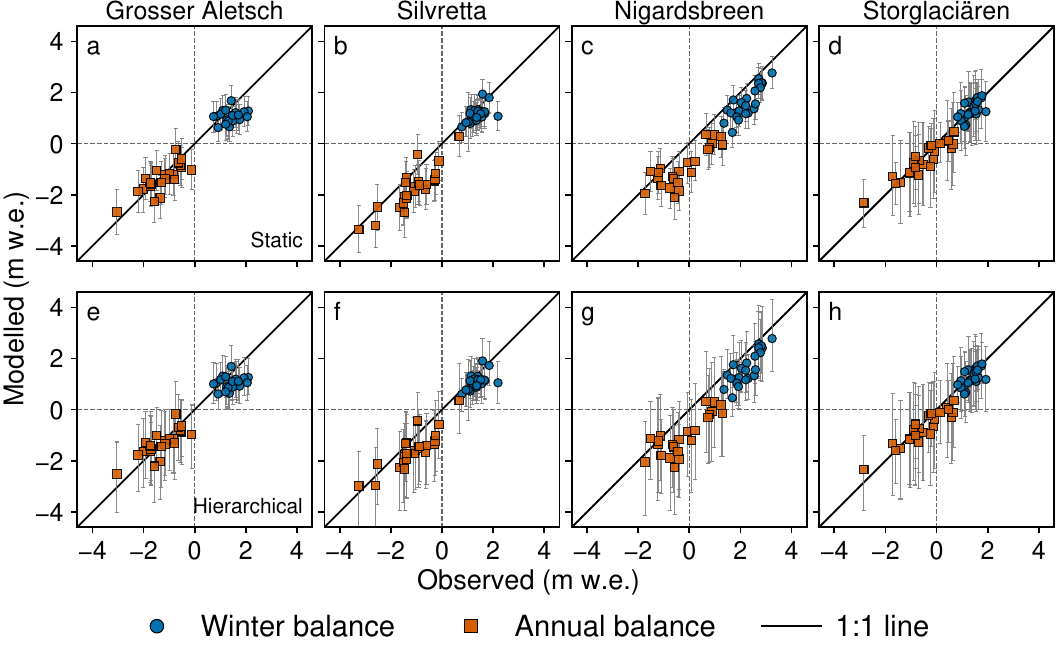}
    \caption{Modelled versus observed glacier-wide mass balances during the validation period after 2000 in Experiment~2 (see Fig.~S6 for the calibration period). Results from static (top) and hierarchical (bottom) inference are shown for (a, e) Grosser Aletsch, (b, f) Silvretta, (c, g) Nigardsbreen, and (d, h) Storglaci\"aren. Points show posterior medians, and error bars indicate the $95\%$ posterior predictive interval including observation noise. Orange and blue symbols denote annual and winter mass balances, respectively.}
    \label{fig: 1:1 plot validation.}
\end{figure}

To assess whether predictive uncertainty was consistent with the observations, we calculated the proportion of observed winter and annual balances falling within the $95\%$ posterior predictive interval (Fig.~\ref{fig: 1:1 plot validation.}; Table~S2). These intervals were obtained by adding Gaussian observation noise, with the standard deviation assumed in the likelihood, to each posterior draw of the corresponding window balance. Taking the overall mean across the four glaciers, static inference covered $94\%$ of winter balances and $96\%$ of annual balances during calibration, close to the nominal level. However, coverage declined to $81\%$ for winter balances and $80\%$ for annual balances during validation, indicating that its predictive intervals were too narrow for years not used for calibration. The largest deficit occurred at Nigardsbreen, where static inference covered $61\%$ of winter balances and $52\%$ of annual balances during validation, compared with $78\%$ and $91\%$, respectively, under hierarchical inference. At Grosser Aletsch, static inference covered only $67\%$ of winter balances during validation, compared with $83\%$ under hierarchical inference. Specifically, the model underestimates winter balances from around 2005 onwards, while winter balances until 2004 fit well (Figs.~\ref{fig: Comparison between glaciers hierarichal.}a and~\ref{fig: 1:1 plot validation.}a, e). This could be due to the introduction of additional monitoring sites, including more detailed measurements of snow water equivalent at the end of the winter season \citep{Geibel2022, GLAMOS2026annual}, which were not in place during the calibration period of the model. Overall, hierarchical inference covered $89\%$ of winter balances and $98\%$ of annual balances during validation, compared with $81\%$ and $80\%$, respectively, under static inference. During calibration, hierarchical coverage was $100\%$ for winter balances and $100\%$ for annual balances, exceeding the nominal level. As such, hierarchical inference was slightly conservative (underconfident) during calibration. Nonetheless, overall the hierarchical approach comes out on top both in terms of well-calibrated uncertainty, as gauged by coverage, and predictive performance, as gauged by the CRPS.

\begin{table*}
\centering
\caption{Mean Continuous Ranked Probability Score (CRPS, m w.e.) of glacier-wide winter and annual mass balances for static and hierarchical inference on four glaciers using observed glacier-wide mass balances from the WGMS and GLAMOS. Calibration covers years up to 2000 and validation the years after. Posterior scores are for the calibrated ensembles and prior scores for ensembles drawn from the prior. For the hierarchical prior, parameters are drawn independently for each year from the prior on the hyperparameter values. Overall means average over all windows of the four glaciers. The lower posterior score for each glacier and column is in bold; ties are not marked.}
\label{tab:crps_static_hierarchical}
\small
\setlength{\tabcolsep}{4pt}
\begin{tabular*}{\textwidth}{@{\extracolsep{\fill}}llcccccccc}
\toprule
 & & \multicolumn{4}{c}{Posterior} & \multicolumn{4}{c}{Prior} \\
\cmidrule(lr){3-6}\cmidrule(lr){7-10}
 & & \multicolumn{2}{c}{Calibration} & \multicolumn{2}{c}{Validation} & \multicolumn{2}{c}{Calibration} & \multicolumn{2}{c}{Validation} \\
\cmidrule(lr){3-4}\cmidrule(lr){5-6}\cmidrule(lr){7-8}\cmidrule(lr){9-10}
Glacier & Method & Winter & Annual & Winter & Annual & Winter & Annual & Winter & Annual \\
\midrule
\csname @@input\endcsname tables/crps_static_hierarchical.tex 
\bottomrule
\end{tabular*}
\end{table*}

\section{Discussion}

\subsection{Advantages of the hybrid gradient-based method}
The maximum a posteriori parameter estimation via optimization in the present study is performed analogously to how deep learning models are trained. As in deep learning, we compute gradients of the loss by backpropagation, the reverse mode of automatic differentiation, and use them to minimise the loss with respect to the model parameters \citep{Murphy2023}. This avoids deriving and implementing gradients manually, which can be tedious and error-prone \citep{aalstad2026hier}, and can make finding the posterior mode more efficient. The exact Hessian made the Laplace approximation cheap to obtain, giving parameter uncertainty and correlations at almost no extra cost beyond optimisation \citep{daxberger2021}, which then serves as the LaPBS proposal.

A further advantage of the gradient-based Laplace approximation is that it naturally provides an informed proposal distribution for particle methods. In the new hybrid LaPBS method, particles can therefore be drawn from regions of high posterior probability rather than from the much broader prior, making the proposal closer to optimal \citep{Rainforth2020}. In Experiment~1a, the LaPBS avoided particle degeneracy associated with the classical PBS and produced a posterior approximation close to the benchmark using a tiny fraction ($0.03\%$) of the $N_\mathrm{e}=10^6$ model runs used for this exhaustive benchmark (Section~`\nameref{subsubsec: results three methods}'). This became particularly important for the hierarchical model, in which the year-specific inference results in a total of 180 parameters, beyond just the 3 static parameters, across the 60 calibration years of the twin experiment. In such high-dimensional settings, sampling from the prior is susceptible to weight degeneracy \citep[e.g.,][]{snyder2008obstacles}, whereas using gradient-based optimisation to design the proposal can keep inference computationally tractable. The same principle could be applied to iterative methods such as the adaptive particle batch smoother \citep[AdaPBS;][]{aalstad2026gmd}, where initialising from a Laplace approximation rather than just the prior may reduce the number of iterations required to approximate the posterior.

\subsection{Hierarchical versus static inference}

Static inference uses complete pooling, implicitly assuming that, aside from observational error, a single time-invariant parameter set can compensate for errors in the forcing and missing model physics to help reproduce mass balance in every year. When this assumption held in Experiment~1a, static inference contained the parameters used to generate the synthetic data within its 95\% intervals. However, when effective model parameters vary among years, as in synthetic Experiment~1b, complete pooling cannot explicitly represent this between-year variability, resulting in model misspecification by design \citep{Brynjarsdottir_2014}. As additional observations are included in the likelihood, the posterior for the shared parameter set can become increasingly narrow. This does not necessarily imply improved predictive performance, because it may instead reflect increasing confidence in an overly restrictive model assumption.

This behaviour was evident in Experiment~1b, where static inference recovered parameter values close to the climatological medians, corresponding to the assumed climatological mean in transformed parameter space $\boldsymbol{\mu}^\star$ in Eq.~\eqref{eq: noise_generation}, used to generate the synthetic data, but could not represent the imposed year-to-year variation. Because a single parameter set had to fit the full calibration record, its posterior distribution for $k_\mathrm{p}$ was narrower than the corresponding distribution of annual parameters under hierarchical inference. Consequently, static inference produced lower predictive coverage, indicating overconfident uncertainty estimates. Thus, although the static parameter estimates represented the central tendency of the annually varying parameters, their posterior uncertainty could not fully account for parameter variation between years.

In contrast, hierarchical inference uses partial pooling: it estimates a climatological distribution while allowing year-specific parameter values to deviate from the climatological median. This structure retains information about between-year variability while sharing information across years. In years with informative observations, the year-specific posterior can be constrained by the data. In years with limited or no observations, parameter estimates shrink towards the inferred climatological distribution, avoiding unconstrained estimates while retaining uncertainty associated with interannual variation \citep{aalstad2026hier}. In our experiments, this resulted in more realistic predictive intervals and similar or slightly improved out-of-sample performance relative to static inference. The improved performance of hierarchical inference is expected from the design of the synthetic Experiment~1b, since (unlike static inference) the associated partial pooling probabilistic model corresponds to the true data-generating model. At the same time, for the real-world observations, hierarchical inference was generally better than static inference during validation, except for the cases discussed in Section~`\nameref{subsec: real world}', while providing more realistic uncertainty estimates. This suggests that the more flexible partial pooling approach, which bridges the extremes of no pooling (annual inference) and complete pooling (static inference), helps provide a better representation of the underlying error dynamics in the atmospheric forcing and the structure of the glacier mass-balance model. 

The temporal partial pooling property is particularly useful for glacier mass-balance applications with incomplete or intermittent observations \citep{aalstad2026hier}. For reanalysis, hierarchical inference can combine observations from measured years with a hyperparameter-level representation of parameter variability to estimate mass balance in unobserved years. For nowcasting, it can provide an informed distribution for current-year parameters before observations become available. For projections, it can propagate well-calibrated uncertainty in the hyperparameters and plausible interannual parameter variability into future mass-balance estimates. While we have focused on a temporal hierarchical inference problem, our hybrid gradient-based approach could also be extended to a spatio-temporal hierarchical model that allows pooling information across glaciers by building on and bridging the recent work of \citet{guillet2026borrowing} and \citet{aalstad2026hier}.

\subsection{Limitations and outlook}

Although our Laplace-based method is relatively inexpensive for identifying a posterior mode, it inherits the limitations of gradient-based optimisation. As the loss function is high-dimensional and non-convex, optimisation may converge to different local minima depending on the initial parameter values or progress slowly across extended flat regions of the objective landscape \citep{Baldi1995grad}. Consequently, models with the same structure but different initialisations can produce different parameter estimates and predictive performance. Running the optimisation from multiple dispersed initial parameter values to either select among or combine the resulting solutions could improve performance. The latter combination approach is the idea behind so-called deep ensemble methods that help provide a useful approximation of multimodal posteriors in Bayesian deep learning \citep{Wilson2020,Pirk2024}. Although we did not test this approach in the present study, a cost--benefit analysis of such methods could be evaluated in future work.

Even when the optimisation successfully identifies a posterior mode, the available observations may be insufficient to uniquely constrain all model parameters. Because of equifinality, different parameter combinations can produce similarly good fits to the observed mass balances \citep{schuster2023glacier}. Including winter balances partly reduces this problem because they constrain winter accumulation independently of summer melt. In contrast, calibration using annual balances alone can allow compensating errors between winter accumulation and summer melt, whereas seasonal calibration reduces these biases \citep{phelps2025regional}. Nevertheless, optimisation may identify parameter values that fit the available observations well without being uniquely identifiable or physically plausible. Additional observations, such as satellite-derived snow-covered area on glaciers, could further reduce equifinality \citep{cremona2025scaf}.

Equifinality also has implications for the Laplace approximation. When parameters compensate for one another, as found for the precipitation factor, degree-day factor, and temperature bias in temperature-index models \citep{rounce2020quantify,schuster2023glacier}, the posterior may contain multiple regions of similarly high probability. Because the Laplace approximation is unimodal, it ignores other modes and describes only the local curvature around the mode identified by optimisation \citep{daxberger2021}. As the particle batch smoother is an importance-sampling method, reweighting can correct mismatches between the Laplace proposal and the target posterior only in regions to which the proposal assigns sufficient probability \citep[Sects.~2.2--2.3]{elvira2021advances}. This was evident in Experiment~1a, where the upper tail of $T_{\mathrm{bias}}$ remained shorter than the benchmark after reweighting (Section~`\nameref{subsubsec: results three methods}') because the Laplace approximation rarely sampled in this region. One potential solution is to run the optimisation from multiple initialisations and combine Laplace approximations centred on the modes identified. Another option is to inflate the covariance of the proposal obtained from the Laplace approximation or use a defensive mixture when importance sampling \citep{aalstad2026hier}. Moreover, it is possible to combine the LaPBS approach with iterative particle methods \citep[e.g.,][]{aalstad2026gmd} to get the best of both worlds by speeding up convergence while potentially guaranteeing the desired particle diversity in challenging cases. The Laplace approximation in LaPBS could also be extended to more expressive variational Bayesian methods \citep{Blei2017,Brinkerhoff2022} to generate proposals that may better handle more complex posterior distributions. Although we did not evaluate these additional approaches in the present study, which focused on the novel LaPBS algorithm that should be directly applicable to any differentiable cryospheric model, further modifications could be assessed in future work.

\section{Conclusion}
In this study, we developed a differentiable temperature-index model in PyTorch to infer model parameters using hybrid data assimilation by combining gradient- and ensemble-based methods. We used L-BFGS to determine the maximum a posteriori (MAP) estimate of model parameters. A Laplace approximation was then used to guide importance sampling to obtain a final particle approximation of the model parameter posterior. To test this framework in a controlled setting, we conducted two twin experiments. First, we used static parameters to generate synthetic glacier-wide winter and annual mass-balance data on Storglaci\"aren, where we compared the performance of the particle batch smoother (PBS), the Laplace approximation, and the new hybrid LaPBS. Second, we generated analogous synthetic observations using annually varying true parameters drawn from a shared climatological distribution, to compare static inference (complete pooling) with hierarchical inference (partial pooling) using the LaPBS. After testing the LaPBS in these controlled twin experiments, we extended our analysis to real data across multiple glaciers. Therein, we compared the static and hierarchical parameter inference on four glaciers, namely Grosser Aletsch, Silvretta, Nigardsbreen, and Storglaci\"aren as a proof of concept. With these experiments, we tried to address two questions: whether a Laplace approximation as the proposal can yield posterior estimates and predictions more efficiently than the PBS alone, and whether this approach can be extended to hierarchical inference to improve upon static inference. Crucially, borrowing from concepts in probabilistic machine learning, the hierarchical approach allows us to learn uncertain hyperparameters that are otherwise implicitly assumed to be known.

In the first twin experiment, the PBS with the prior as proposal obtained just 1 effective particle (diversity ratio $0.33\%$), resulting in complete particle degeneracy. Using the LaPBS with the Laplace approximation as proposal, the diversity ratio improved drastically (to 89\%). The Laplace approximation alone missed the upper tail of the posterior, but the hybrid LaPBS came close to the benchmark posterior using only a small fraction of the model runs ($300$ versus $10^{6}$ particles). In the second twin experiment, in which synthetic data were generated using yearly parameter values, hierarchical parameter inference recovered the annually varying parameters well. Static parameter inference recovered the median values, but it was overconfident relative to hierarchical inference, with a narrower uncertainty range. As a result, predictive interval coverage was higher under hierarchical inference than under static inference.

In the real experiment, we tested how well static and hierarchical inference infer parameters. For most cases, the ensemble obtained via hierarchical parameter inference showed lower (i.e., better) mean CRPS, which is a probabilistic generalisation of mean absolute error. Averaged over the four glaciers, hierarchical inference achieved lower CRPS values than static inference during both calibration and validation. Overall, hierarchical inference provides better-calibrated uncertainty and improved skill compared to the often overconfident probabilistic predictions obtained via static inference. The proposed hybrid LaPBS method thus provides a promising avenue to facilitate rapid Bayesian learning \emph{and} data assimilation for glacier mass-balance models by leveraging automatic differentiation.

\section{Supplementary material}
The supplementary material for this article can be found at (link)

\section{Author contributions}
PSM and KA initiated and designed the study, and developed the methodology. PSM wrote the model code, performed all calculations and made all figures. PSM wrote the paper with substantial contributions from KA. RH provided feedback to the paper. All authors discussed the results and contributed to their interpretation.

\section{Acknowledgment}
This work was supported by the European Research Council Advanced Grant GLACMASS (101096057), the Research Council of Norway (grant 324131) and NASA grant 80NSSC20K1296. Large language models (OpenAI GPT 5.4 provided by GPT UiO and Claude Opus 5.5) were used to debug and refactor the analysis code, and proofread the manuscript and supplement. The authors verified all the code and the outputs, wrote the text, decided which suggestions to adopt, and assume full responsibility for the content.

\section{Competing interest statement}
The authors declare no competing interests.

\section{Data and software availability}
The code prepared for this study will be made available on GitHub after acceptance of the manuscript. 

\bibliography{bibtex-calibration}

@book{Craiu2026,
    editor={Craiu, R. V. and Vats, D. and Jones, G. L. and Brooks, S. and Gelman, A. and Meng, X.-L.},
    title={Handbook of {M}arkov Chain {M}onte {C}arlo},
    edition={2},
    publisher={CRC},
    year={2026},
    DOI={10.1201/9781003453420}
}

@book{Evensen2022, 
author={Evensen, G. and Vossepoel, F. C. and  van Leeuwen, P. J.}, 
title={Data Assimilation Fundamentals}, 
year={2022}, 
publisher={Springer}, 
DOI={10.1007/978-3-030-96709-3}, 
}

@book{McElreath2020,
    title={Statistical Rethinking: A {B}ayesian Course with Examples in {R} and {S}tan},
    author={McElreath, R.},
    year={2020},
    edition={2},
    doi={10.1201/9780429029608},
    publisher={CRC}
}

@article{Schillings2020,
    author={Schillings, C. and Sprungk, B. and Wacker, P.},
    title={On the convergence of the {L}aplace approximation and noise-level-robustness of {L}aplace-based {M}onte {C}arlo methods for {B}ayesian inverse problems},
    journal={Numer. Math.},
    year={2020},
    volume={145},
    number={4},
    pages={915--971},
    doi={10.1007/s00211-020-01131-1}
}

@article{Blei2017,
author = {Blei, David M. and Kucukelbir, Alp and McAuliffe, Jon D.},
title = {Variational Inference: A Review for Statisticians},
journal = {J. Am. Stat. Assoc.},
volume = {112},
number = {518},
pages = {859--877},
year = {2017},
publisher = {Taylor \& Francis},
doi = {10.1080/01621459.2017.1285773},
}

@article {Margulis2015,
      author = "Steven A.  Margulis and Manuela  Girotto and Gonzalo  Cortés and Michael  Durand",
      title = {A Particle Batch Smoother Approach to Snow Water Equivalent Estimation},
      journal = "J. Hydrometeorol.",
      year = "2015",
      volume = "16",
      number = "4",
      DOI = "10.1175/JHM-D-14-0177.1",
      pages=      "1752--1772",
}

@article{Rainforth2020,
  author  = {Tom Rainforth and Adam Golinski and Frank Wood and Sheheryar Zaidi},
  title   = {Target-Aware {B}ayesian Inference: How to Beat Optimal Conventional Estimators},
  journal = {J. Mach. Learn. Res.},
  year    = {2020},
  volume  = {21},
  number  = {88},
  pages   = {1--54},
  url     = {http://jmlr.org/papers/v21/19-102.html}
}

@article{Elvira2022,
    author={Elvira, V. and Martino, L. and Robert, C. P.},
    title={Rethinking the Effective Sample Size},
    journal={Int. Stat. Rev.},
    year={2022},
    DOI={10.1111/insr.12500},
    volume={90},
    number={3},
    pages={525--550}
}

@article{Sapienza2025,
  title = {Differentiable programming for differential equations: a review},
  author = {Facundo Sapienza and Jordi Bolibar and Frank Schäfer and Brian Groenke and Avik Pal and Victor Boussange and Patrick Heimbach and Giles Hooker and Fernando Pérez and Per-Olof Persson and Christopher Rackauckas},
  journal = {SIAM Rev.},
  volume = {68},
  number = {4},
  pages = {749--819},
  year = {2026},
  doi = {10.1137/24M1669062}
}

@book{Murphy2023,
 author={Murphy, K. P.},
 title={Probabilistic Machine Learning: Advanced Topics},
 publisher={MIT Press},
 year={2023},
 url={http://probml.github.io/book2},
}

@article{hugonnet2021accelerated,
  doi={10.1038/s41586-021-03436-z},
  title={Accelerated global glacier mass loss in the early twenty-first century},
  author={Hugonnet, Romain and McNabb, Robert and Berthier, Etienne and Menounos, Brian and Nuth, Christopher and Girod, Luc and Farinotti, Daniel and Huss, Matthias and Dussaillant, Ines and Brun, Fanny and K{\"a}{\"a}b, Andreas},
  journal={Nature},
  volume={592},
  number={7856},
  pages={726--731},
  year={2021},
  publisher={Nature Publishing Group UK London}
}

@misc{rgi2023,
  author       = {{RGI Consortium}},
  title        = {{R}andolph {G}lacier {I}nventory -- A Dataset of Global Glacier Outlines ({NSIDC}-0770, Version 7)},
  year         = {2023},
  howpublished = {NASA National Snow and Ice Data Center Distributed Active Archive Center, Boulder, Colorado, USA},
  doi          = {10.5067/F6JMOVY5NAVZ},
  note         = {Accessed 27 July 2026}
}

@article{rounce2023global,
  doi={10.1126/science.abo1324},
  title={Global glacier change in the 21st century: Every increase in temperature matters},
  author={Rounce, David R and Hock, Regine and Maussion, Fabien and Hugonnet, Romain and Kochtitzky, William and Huss, Matthias and Berthier, Etienne and Brinkerhoff, Douglas and Compagno, Loris and Copland, Luke and Farinotti, Daniel and Menounos, Brian and McNabb, Robert W.},
  journal={Science},
  volume={379},
  number={6627},
  pages={78--83},
  year={2023},
  publisher={American Association for the Advancement of Science}
}

@article{marzeion2012past,
  doi={10.5194/tc-6-1295-2012},
  title={Past and future sea-level change from the surface mass balance of glaciers},
  author={Marzeion, Ben and Jarosch, A. H. and Hofer, Marlis},
  journal={Cryosphere},
  volume={6},
  number={6},
  pages={1295--1322},
  year={2012},
  publisher={Copernicus GmbH}
}

@article{radic2014regional,
  doi={10.1007/s00382-013-1719-7},
  title={Regional and global projections of twenty-first century glacier mass changes in response to climate scenarios from global climate models},
  author={Radi{\'c}, Valentina and Bliss, Andrew and Beedlow, A Cody and Hock, Regine and Miles, Evan and Cogley, J Graham},
  journal={Clim. Dyn.},
  volume={42},
  number={1},
  pages={37--58},
  year={2014},
  publisher={Springer}
}

@article{huss2015new,
  doi={10.3389/feart.2015.00054},
  title={A new model for global glacier change and sea-level rise},
  author={Huss, Matthias and Hock, Regine},
  journal={Front. Earth Sci.},
  volume={3},
  pages={54},
  year={2015},
  publisher={Frontiers Media SA}
}

@article{radic2011regionally,
  doi={10.1038/ngeo1052},
  title={Regionally differentiated contribution of mountain glaciers and ice caps to future sea-level rise},
  author={Radi{\'c}, Valentina and Hock, Regine},
  journal={Nat. Geosci.},
  volume={4},
  number={2},
  pages={91--94},
  year={2011},
  publisher={Nature Publishing Group UK London}
}

@article{rounce2020quantify, 
    title={Quantifying parameter uncertainty in a large-scale glacier evolution model using {B}ayesian inference: application to {H}igh {M}ountain {A}sia}, 
    volume={66}, 
    DOI={10.1017/jog.2019.91}, 
    number={256}, 
    journal={J. Glaciol.}, 
    author={Rounce, David R. and Khurana, Tushar and Short, Margaret B. and Hock, Regine and Shean, David E. and Brinkerhoff, Douglas J.}, 
    year={2020}, 
    pages={175--187}
}

@article{baydin2018automatic,
  doi={10.48550/arXiv.1502.05767},
  title={Automatic differentiation in machine learning: a survey},
  author={Baydin, Atilim Gunes and Pearlmutter, Barak A and Radul, Alexey Andreyevich and Siskind, Jeffrey Mark},
  journal={J. Mach. Learn. Res.},
  volume={18},
  number={153},
  pages={1--43},
  year={2018},
  publisher={Microtome Publishing}
}

@article{hersbach2020era5,
  doi={10.1002/qj.3803},
  title={The {ERA5} global reanalysis},
  author={Hersbach, Hans and Bell, Bill and Berrisford, Paul and Hirahara, Shoji and Hor{\'a}nyi, Andr{\'a}s and Mu{\~n}oz-Sabater, Joaqu{\'\i}n and Nicolas, Julien and Peubey, Carole and Radu, Raluca and Schepers, Dinand and Simmons, Adrian and Soci, Cornel and Abdalla, Saleh and Abellan, Xavier and Balsamo, Gianpaolo and Bechtold, Peter and Biavati, Gionata and Bidlot, Jean and Bonavita, Massimo and De Chiara, Giovanna and Dahlgren, Per and Dee, Dick and Diamantakis, Michail and Dragani, Rossana and Flemming, Johannes and Forbes, Richard and Fuentes, Manuel and Geer, Alan and Haimberger, Leo and Healy, Sean and Hogan, Robin J. and H{\'o}lm, El{\'\i}as and Janiskov{\'a}, Marta and Keeley, Sarah and Laloyaux, Patrick and Lopez, Philippe and Lupu, Cristina and Radnoti, Gabor and de Rosnay, Patricia and Rozum, Iryna and Vamborg, Freja and Villaume, Sebastien and Th{\'e}paut, Jean-No{\"e}l},
  journal={Q. J. R. Meteorol. Soc.},
  volume={146},
  number={730},
  pages={1999--2049},
  year={2020},
  publisher={Wiley Online Library}
}

@article{AlonsoGonzalez2022, 
author={Alonso-Gonz\'{a}lez, E. and Aalstad, K. and Baba, M. W. and Revuelto, J. and L\'{o}pez-Moreno, J. I. and Fiddes, J. and Essery, R. and Gascoin, S.}, 
title={The {M}ultiple {S}now {D}ata {A}ssimilation {S}ystem ({M}u{SA} v1.0)}, 
year={2022}, 
journal={Geosci. Model Dev.}, 
volume={15}, 
number={24}, 
pages={9127--9155}, 
DOI={10.5194/gmd-15-9127-2022} 
}

@article{MacKay1998,
    author={MacKay, D. J. C.},
    title={Choice of Basis for {L}aplace Approximation},
    year={1998},
    pages={77--86},
    journal={Mach. Learn.},
    volume={33},
    number={1},
    DOI={10.1023/A:1007558615313}
}

@article{MacKay1992,
    author={MacKay, D. J. C.},
    title={{B}ayesian Interpolation},
    year={1992},
    journal={Neural Comput.},
    volume={4},
    number={3},
    pages={415--447},
    DOI={10.1162/neco.1992.4.3.415}
}

@book{Rasmussen2005,
    author={Rasmussen, C. E. and Williams, C. K. I.},
    title={{G}aussian Processes for Machine Learning},
    year={2005},
    publisher={MIT Press},
    isbn={9780262256834},
    DOI={10.7551/mitpress/3206.001.0001}
}

@article{hock2003temperature,
  doi={10.1016/s0022-1694(03)00257-9},
  title={Temperature index melt modelling in mountain areas},
  author={Hock, Regine},
  journal={J. Hydrol.},
  volume={282},
  number={1-4},
  pages={104--115},
  year={2003},
  publisher={Elsevier}
}

@article{hock2019glaciermip,
  doi={10.1017/jog.2019.22},
  title={{G}lacier{MIP}--A model intercomparison of global-scale glacier mass-balance models and projections},
  author={Hock, Regine and Bliss, Andrew and Marzeion, Ben and Giesen, Rianne H and Hirabayashi, Yukiko and Huss, Matthias and Radi{\'c}, Valentina and Slangen, Aim{\'e}e B. A.},
  journal={J. Glaciol.},
  volume={65},
  number={251},
  pages={453--467},
  year={2019},
  publisher={Cambridge University Press}
}

@article{schuster2023glacier,
  doi={10.1017/aog.2023.57},
  title={Glacier projections sensitivity to temperature-index model choices and calibration strategies},
  author={Schuster, Lilian and Rounce, David R and Maussion, Fabien},
  journal={Ann. Glaciol.},
  volume={64},
  number={92},
  pages={293--308},
  year={2023},
  publisher={Cambridge University Press}
}

@Article{oggmgeopaper,
AUTHOR = {Maussion, F. and Butenko, A. and Champollion, N. and
          Dusch, M. and Eis, J. and Fourteau, K. and Gregor, P. and
          Jarosch, A. H. and Landmann, J. and Oesterle, F. and
          Recinos, B. and Rothenpieler, T. and Vlug, A. and Wild, C. T. and
          Marzeion, B.},
TITLE = {The {O}pen {G}lobal {G}lacier {M}odel ({OGGM}) v1.1},
JOURNAL = {Geosci. Model Dev.},
VOLUME = {12},
NUMBER = {3},
YEAR = {2019},
PAGES = {909--931},
URL = {https://www.geosci-model-dev.net/12/909/2019/},
DOI={10.5194/gmd-12-909-2019}
}

@article{zekollari2024twenty,
  doi={10.5194/tc-18-5045-2024},
  title={Twenty-first century global glacier evolution under {CMIP6} scenarios and the role of glacier-specific observations},
  author={Zekollari, Harry and Huss, Matthias and Schuster, Lilian and Maussion, Fabien and Rounce, David R and Aguayo, Rodrigo and Champollion, Nicolas and Compagno, Loris and Hugonnet, Romain and Marzeion, Ben and Mojtabavi, Seyedhamidreza and Farinotti, Daniel},
  journal={Cryosphere},
  volume={18},
  number={11},
  pages={5045--5066},
  year={2024},
  publisher={Copernicus Publications G{\"o}ttingen, Germany}
}

@article{phelps2025regional,
  doi={10.1017/s0022143025100531},
  title={Regional glacier melt modeling: insights from surface energy balance and positive degree-day comparisons},
  author={Phelps, Hannah and Radi{\'c}, Valentina and Williamson, Scott N},
  journal={J. Glaciol.},
  volume={71},
  pages={e91},
  year={2025},
  publisher={Cambridge University Press}
}

@article{zemp2013reanalysing,
  title={Reanalysing glacier mass balance measurement series},
  author={Zemp, Michael and Thibert, Emmanuel and Huss, Matthias and Stumm, Dorothea and Rolstad Denby, Cecilie and Nuth, Chris and Nussbaumer, Samuel U and Moholdt, Geir and Mercer, Andrew and Mayer, Christoph and Joerg, Philip C. and Jansson, Peter and Hynek, Bernhard and Fischer, Andrea and Escher-Vetter, Heidi and Elveh{\o}y, Hallgeir and Andreassen, Liss M.},
  journal={Cryosphere},
  volume={7},
  number={4},
  pages={1227--1245},
  year={2013},
  doi={10.5194/tc-7-1227-2013},
  publisher={Copernicus Publications G{\"o}ttingen, Germany}
}

@article{jennings2018spatial,
  doi={10.1038/s41467-018-03629-7},
  title={Spatial variation of the rain--snow temperature threshold across the {N}orthern {H}emisphere},
  author={Jennings, Keith S and Winchell, Taylor S and Livneh, Ben and Molotch, Noah P},
  journal={Nat. Commun.},
  volume={9},
  number={1},
  pages={1148},
  year={2018},
  publisher={Nature Publishing Group UK London}
}

@book{mackay2003information,
  title={Information Theory, Inference \& Learning Algorithms},
  author={MacKay, David J. C.},
  year={2003},
  isbn={0521642981},
  publisher={Cambridge University Press},
  address={Cambridge, UK}
}

@article{papaspiliopoulos2007general,
  doi={10.1214/088342307000000014},
  title={A general framework for the parametrization of hierarchical models},
  author={Papaspiliopoulos, Omiros and Roberts, Gareth O and Sk{\"o}ld, Martin},
  journal={Stat. Sci.},
  volume={22},
  number={1},
  pages={59--73},
  year={2007},
  publisher={Institute of Mathematical Statistics}
}

@article{nocedal1980updating,
  doi={10.1090/s0025-5718-1980-0572855-7},
  title={Updating quasi-{N}ewton matrices with limited storage},
  author={Nocedal, Jorge},
  journal={Math. Comput.},
  volume={35},
  number={151},
  pages={773--782},
  year={1980}
}

@article{gneiting2005calibrated,
  doi={10.1175/mwr2904.1},
  title={Calibrated probabilistic forecasting using ensemble model output statistics and minimum {CRPS} estimation},
  author={Gneiting, Tilmann and Raftery, Adrian E and Westveld, III, Anton H. and Goldman, Tom},
  journal={Mon. Weather Rev.},
  volume={133},
  number={5},
  pages={1098--1118},
  year={2005}
}

@article{glambie2025community,
  doi={10.1038/s41586-024-08545-z},
author = {{The GLaMBIE Team}},
  title={Community estimate of global glacier mass changes from 2000 to 2023},
  journal={Nature},
  volume={639},
  number={8054},
  pages={382--388},
  year={2025},
  publisher={Nature Publishing Group UK London}
}

@article{marzeion2020partition,
author = {Marzeion, Ben and Hock, Regine and Anderson, Brian and Bliss, Andrew and Champollion, Nicolas and Fujita, Koji and Huss, Matthias and Immerzeel, Walter W. and Kraaijenbrink, Philip and Malles, Jan-Hendrik and Maussion, Fabien and Radić, Valentina and Rounce, David R. and Sakai, Akiko and Shannon, Sarah and van de Wal, Roderik and Zekollari, Harry},
title = {Partitioning the Uncertainty of Ensemble Projections of Global Glacier Mass Change},
journal = {Earth's Future},
volume = {8},
number = {7},
pages = {e2019EF001470},
doi = {10.1029/2019EF001470},
year = {2020}
}

@article{
zekollari2025glaciermip,
author = {Harry Zekollari  and Lilian Schuster  and Fabien Maussion  and Regine Hock  and Ben Marzeion  and David R. Rounce  and Loris Compagno  and Koji Fujita  and Matthias Huss  and Megan James  and Philip D. A. Kraaijenbrink  and William H. Lipscomb  and Samar Minallah  and Moritz Oberrauch  and Lander Van Tricht  and Nicolas Champollion  and Tamsin Edwards  and Daniel Farinotti  and Walter Immerzeel  and Gunter Leguy  and Akiko Sakai },
title = {Glacier preservation doubled by limiting warming to 1.5°{C} versus 2.7°{C}},
journal = {Science},
volume = {388},
number = {6750},
pages = {979--983},
year = {2025},
DOI={10.1126/science.adu4675},
}

@article{sjursen2023calibration, 
title={{B}ayesian parameter estimation in glacier mass-balance modelling using observations with distinct temporal resolutions and uncertainties}, volume={69}, 
DOI={10.1017/jog.2023.62}, 
number={278}, 
journal={J. Glaciol.}, 
author={Sjursen, Kamilla H. and Dunse, Thorben and Tambue, Antoine and Schuler, Thomas V. and Andreassen, Liss M.}, 
year={2023}, 
pages={1803--1822}
}

@article{sjursen2025application, 
title={Spatiotemporal mass-balance variability of {J}ostedalsbreen Ice Cap, {N}orway, revealed by a temperature-index model using {B}ayesian inference}, volume={66}, 
DOI={10.1017/aog.2024.41}, 
journal={Ann. Glaciol.}, 
author={Sjursen, Kamilla Hauknes and Dunse, Thorben and Schuler, Thomas Vikhamar and Andreassen, Liss Marie and Åkesson, Henning}, 
year={2025}, 
pages={e1}
}

@article{cao2025, 
title={{B}ayesian data assimilation on an {A}rctic glacier: learning from large ensemble twin experiments}, 
volume={71}, 
DOI={10.1017/jog.2025.10101}, 
journal={J. Glaciol.}, 
author={Cao, Wenxue and Aalstad, Kristoffer and Schmidt, Louise Steffensen and Westermann, Sebastian and Schuler, Thomas V.}, year={2025}, 
pages={e121}
}

@Article{landmann2021neartime,
AUTHOR = {Landmann, J. M. and K\"unsch, H. R. and Huss, M. and Ogier, C. and Kalisch, M. and Farinotti, D.},
TITLE = {Assimilating near-real-time mass balance stake readings into a model ensemble using a particle filter},
JOURNAL = {Cryosphere},
VOLUME = {15},
YEAR = {2021},
NUMBER = {11},
PAGES = {5017--5040},
URL = {https://tc.copernicus.org/articles/15/5017/2021/},
DOI={10.5194/tc-15-5017-2021}
}

@Article{aalstad2026gmd,
AUTHOR = {Aalstad, K. and Alonso-Gonz\'alez, E. and Pirk, N. and Westermann, S. and Willmes, C. and Yang, R.},
TITLE = {Evolving beyond collapse: an adaptive particle batch smoother for cryospheric data assimilation},
JOURNAL = {Geosci. Model Dev.},
VOLUME = {19},
YEAR = {2026},
NUMBER = {18},
PAGES = {8565--8596},
DOI = {10.5194/gmd-19-8565-2026}
}

@article{maslov2026glaunti,
  author = {Maslov, K. A. and Schellenberger, T. and Persello, C. and Stein, A.},
  title = {{G}la{U}n{TI}: a hybrid physics--machine learning model enables transferable glacier surface mass balance estimation},
  journal = {Cryosphere},
  volume = {20},
  number = {10},
  pages = {6045--6070},
  year = {2026},
  doi = {10.5194/tc-20-6045-2026}
}

@article{brinkerhoff2025demise,
  author  = {Brinkerhoff, D. J. and Tober, B. S. and Daniel, M. and Devaux-Chupin, V. and Christoffersen, M. S. and Holt, J. W. and Larsen, C. F. and Fahnestock, M. and Loso, M. G. and Timm, K. M. F. and Mitchell, R. C. and Truffer, M.},
  title   = {The demise of the world's largest piedmont glacier: a probabilistic forecast},
  journal = {Cryosphere},
  volume  = {19},
  number  = {6},
  pages   = {2321--2353},
  year    = {2025},
  doi     = {10.5194/tc-19-2321-2025}
}

@article{Brinkerhoff2022,
title = {Variational inference at glacier scale},
journal = {J. Comput. Phys.},
volume = {459},
pages = {111095},
year = {2022},
issn = {0021-9991},
doi = {10.1016/j.jcp.2022.111095},
author = {Douglas J. Brinkerhoff},
}

@inproceedings{paszke2019pytorch,
      title={{P}y{T}orch: An Imperative Style, High-Performance Deep Learning Library},
      booktitle={Adv. Neural Inf. Process. Syst.},
      volume={32},
      pages={8024--8035},
      publisher={Curran Associates, Inc.},
      author={Adam Paszke and Sam Gross and Francisco Massa and Adam Lerer and James Bradbury and Gregory Chanan and Trevor Killeen and Zeming Lin and Natalia Gimelshein and Luca Antiga and Alban Desmaison and Andreas Köpf and Edward Yang and Zach DeVito and Martin Raison and Alykhan Tejani and Sasank Chilamkurthy and Benoit Steiner and Lu Fang and Junjie Bai and Soumith Chintala},
      year={2019},
      doi={10.48550/arXiv.1912.01703}
}

@Article{jordi2023odinn,
AUTHOR = {Bolibar, J. and Sapienza, F. and Maussion, F. and Lguensat, R. and Wouters, B. and P\'erez, F.},
TITLE = {Universal differential equations for glacier ice flow modelling},
JOURNAL = {Geosci. Model Dev.},
VOLUME = {16},
YEAR = {2023},
NUMBER = {22},
PAGES = {6671--6687},
DOI={10.5194/gmd-16-6671-2023}
}

@article {snyder2008obstacles,
      author = "Chris Snyder and Thomas Bengtsson and Peter Bickel and Jeff Anderson",
      title = "Obstacles to High-Dimensional Particle Filtering",
      journal = "Mon. Weather Rev.",
      year = "2008",
      publisher = "American Meteorological Society",
      address = "Boston MA, USA",
      volume = "136",
      number = "12",
      doi = "10.1175/2008MWR2529.1",
      pages= "4629--4640",
}

@article{Brynjarsdottir_2014,
DOI={10.1088/0266-5611/30/11/114007},
year = {2014},
month = {oct},
publisher = {IOP Publishing},
volume = {30},
number = {11},
pages = {114007},
author = {Brynjarsdóttir, Jenný and O'Hagan, Anthony},
title = {Learning about physical parameters: the importance of model discrepancy},
journal = {Inverse Probl.},
}

@ARTICLE{Baldi1995grad,
  author={Baldi, P.},
  journal={IEEE Trans. Neural Netw.}, 
  title={Gradient descent learning algorithm overview: a general dynamical systems perspective}, 
  year={1995},
  volume={6},
  number={1},
  pages={182--195},
  DOI={10.1109/72.363438}}

@article{cremona2025scaf, 
title={Constraining sub-seasonal glacier mass balance in the {S}wiss {A}lps using {S}entinel-2-derived snow-cover observations}, 
volume={71}, 
DOI={10.1017/jog.2025.1}, 
journal={J. Glaciol.}, 
author={Cremona, Aaron and Huss, Matthias and Landmann, Johannes M. and Schwaizer, Gabriele and Paul, Frank and Farinotti, Daniel}, 
year={2025}, 
pages={e25}
}

@inproceedings{daxberger2021,
author = {Daxberger, Erik and Kristiadi, Agustinus and Immer, Alexander and Eschenhagen, Runa and Bauer, Matthias and Hennig, Philipp},
title = {{L}aplace redux -- effortless {B}ayesian deep learning},
year = {2021},
booktitle = {Adv. Neural Inf. Process. Syst.},
volume = {34},
pages = {20089--20103},
publisher = {Curran Associates, Inc.},
doi = {10.48550/arXiv.2106.14806}
}

@incollection{elvira2021advances,
author = {Elvira, Víctor and Martino, Luca},
publisher = {John Wiley \& Sons, Ltd},
isbn = {9781118445112},
title = {Advances in Importance Sampling},
booktitle = {Wiley StatsRef: Statistics Reference Online},
pages = {1--14},
doi = {10.1002/9781118445112.stat08284},
year = {2021},
}

@article{vanleeuwen2019,
author = {van Leeuwen, Peter Jan and Künsch, Hans R. and Nerger, Lars and Potthast, Roland and Reich, Sebastian},
title = {Particle filters for high-dimensional geoscience applications: A review},
journal = {Q. J. R. Meteorol. Soc.},
volume = {145},
number = {723},
pages = {2335--2365},
doi = {10.1002/qj.3551},
url = {https://rmets.onlinelibrary.wiley.com/doi/abs/10.1002/qj.3551},
eprint = {https://rmets.onlinelibrary.wiley.com/doi/pdf/10.1002/qj.3551},
year = {2019}
}

@misc{etopo2022,
  author    = {{NOAA National Centers for Environmental Information}},
  title     = {{ETOPO} 2022 15 Arc-Second {G}lobal {R}elief {M}odel},
  year      = {2022},
  howpublished = {NOAA National Centers for Environmental Information},
  doi       = {10.25921/fd45-gt74},
  url       = {https://doi.org/10.25921/fd45-gt74},
  note      = {Accessed 22 October 2026}
}

@misc{copernicusdem,
  author    = {{European Space Agency}},
  title     = {{C}opernicus {G}lobal {D}igital {E}levation {M}odel ({GLO-30})},
  year      = {2024},
  howpublished = {European Space Agency},
  doi       = {10.5270/ESA-c5d3d65},
  url       = {https://doi.org/10.5270/ESA-c5d3d65}
}

@misc{WGMS2026fog,
  author       = {{WGMS}},
  title        = {{F}luctuations of {G}laciers ({FoG}) {D}atabase},
  year         = {2026},
  howpublished = {World Glacier Monitoring Service (WGMS), Zurich, Switzerland},
  doi          = {10.5904/wgms-fog-2026-02-10},
  url          = {https://doi.org/10.5904/wgms-fog-2026-02-10}
}

@misc{GLAMOS2025,
  author       = {{GLAMOS}},
  title        = {{S}wiss {G}lacier {M}ass {B}alance, release 2025},
  year         = {2025},
  howpublished    = {Glacier Monitoring Switzerland},
  doi          = {10.18750/massbalance.2025.r2025},
  url          = {https://doi.org/10.18750/massbalance.2025.r2025}
}

@misc{GLAMOS2026annual,
  author       = {{GLAMOS}},
  title        = {Annual mass balance on {S}wiss glaciers in 2025/2026},
  howpublished = {Glacier Monitoring Switzerland, annual mass balance report},
  year         = {2026},
  doi          = {10.18752/annualrep_2026},
  url          = {https://doi.org/10.18752/annualrep_2026}
}

@article{Geibel2022,
  author       = {Geibel, Lea and Huss, Matthias and Kurzb{\"o}ck, Claudia and Hodel, Elias and Bauder, Andreas and Farinotti, Daniel},
  title        = {Rescue and homogenization of 140 years of glacier mass balance data in {S}witzerland},
  journal      = {Earth Syst. Sci. Data},
  volume       = {14},
  number       = {7},
  pages        = {3293--3312},
  year         = {2022},
  doi          = {10.5194/essd-14-3293-2022}
}

@article{Pirk2024,
    author={Pirk, N. and Aalstad, K. and Mannerfelt, E. S. and Clayer, F. and de Wit, H. and Christiansen, C. T. and Althuizen, I. and Lee, H. and Westermann, S.},
    title={Disaggregating the carbon exchange of degrading permafrost peatlands using {B}ayesian deep learning},
    year={2024},    
    journal={Geophys. Res. Lett.},
    volume={51},
    number={10},
    pages={e2024GL109283},
    doi={10.1029/2024GL109283}
}

@inproceedings{Wilson2020,
 author = {Wilson, Andrew G and Izmailov, Pavel},
 booktitle = {Adv. Neural Inf. Process. Syst.},
 editor = {H. Larochelle and M. Ranzato and R. Hadsell and M. F. Balcan and H. Lin},
 pages = {4697--4708},
 publisher = {Curran Associates, Inc.},
 title = {{B}ayesian Deep Learning and a Probabilistic Perspective of Generalization},
 volume = {33},
 year = {2020},
 doi = {10.48550/arXiv.2002.08791}
}

@misc{aalstad2026hier,
  author       = {Aalstad, Kristoffer and Alonso-Gonz{\'a}lez, Esteban and Fiddes, Joel and Groenke, Brian and Guillet, Gregoire and Hock, Regine and Luks, Bart{\l}omiej and Pirk, Norbert and Westermann, Sebastian and Y{\i}lmaz, Yeliz A.},
  title        = {Climate-informed cryospheric reanalysis via hierarchical {B}ayesian data assimilation},
  year         = {2026},
  howpublished = {arXiv preprint},
  doi          = {10.48550/arXiv.2609.36077}
}

@misc{guillet2026borrowing,
  author       = {Guillet, Gregoire and Aalstad, Kristoffer and Hock, Regine},
  title        = {Borrowing strength: a hierarchical glacier reanalysis through a robust particle filter},
  year         = {2026},
  howpublished = {ESS Open Archive preprint},
  doi          = {10.22541/essoar.176798022.26204512/v1}
}

@misc{cao2026quantity,
  author       = {Cao, Wenxue and Aalstad, Kristoffer and Schmidt, Louise S. and Schuler, Thomas V.},
  title        = {Quantity, quality, and timing: Guiding glacier data assimilation strategies in the high {A}rctic},
  year         = {2026},
  howpublished = {arXiv preprint},
  doi          = {10.48550/arXiv.2609.08767}
}

@article{yang2026joint,
  author  = {Yang, Ruitang and Ultee, Lizz and Aalstad, Kristoffer and Debolskiy, Matvey V. and Hock, Regine and Schmitt, Patrick and Rounce, David and Li, Tian},
  title   = {Joint {B}ayesian calibration of frontal ablation and climatic mass balance in global glacier models ({PyGEM-OGGM-SERMeQ} v1.0)},
  journal = {Geosci. Model Dev.},
  volume  = {19},
  number  = {22},
  pages   = {11389--11403},
  year    = {2026},
  doi     = {10.5194/gmd-19-11389-2026}
}

@article{hock1997areal, 
    title={Areal melt and discharge modelling of {S}torglaci{\"a}ren, {S}weden}, volume={24}, 
    DOI={10.3189/S0260305500012192}, 
    journal={Ann. Glaciol.}, 
    author={Hock, Regine and Noetzli, Christian}, 
    year={1997}, 
    pages={211--216}
}
\bibliographystyle{igs}

\end{document}